\documentclass{iopjournal}
\usepackage{fix-cm}
\usepackage{amsmath}
\usepackage{amssymb}
\usepackage{mathtools}
\usepackage{bm}
\usepackage{booktabs}
\usepackage{multirow}
\usepackage{array}
\usepackage{longtable}
\usepackage{tikz}
\usepackage{array}
\usepackage{booktabs}
\usepackage{tabularx}
\usepackage{graphicx}
\usepackage{multirow}
\usepackage[scr=boondoxo]{mathalpha}
\usepackage{amsmath,amssymb}
\usepackage[scr=boondoxo]{mathalpha}

\usepackage{amsmath}
\usepackage{graphicx}
\usepackage{tikz}
\usetikzlibrary{arrows.meta,positioning}

\usepackage{titlesec}

\usepackage{titlesec}

\usepackage{titlesec}

\titleformat{\section}[block]
  {\normalfont\Large\bfseries}
  {\thesection}{1em}{}

\titlespacing*{\section}
  {0pt}{18pt}{8pt}

\titleformat{\subsection}[block]
  {\normalfont\large\bfseries}
  {\thesubsection}{1em}{}

\titlespacing*{\subsection}
  {0pt}{14pt}{6pt}

\titleformat{\subsubsection}[block]
  {\normalfont\normalsize\bfseries}
  {\thesubsubsection}{1em}{}

\titlespacing*{\subsubsection}
  {0pt}{12pt}{5pt}

\usepackage{xcolor}
\usepackage{ragged2e}
\usepackage{microtype}

\usepackage{amsmath,amssymb}
\usepackage{bm}
\RequirePackage{graphicx}
\RequirePackage{mathptmx}
\RequirePackage{latexsym}
\RequirePackage[numbers,sort&compress]{natbib}
\hypersetup{colorlinks,citecolor=blue,urlcolor=blue,linkcolor=blue}

\renewcommand{\articletype}[1]{}

\begin{document}
\pagestyle{plain}
\articletype{Paper}

\title{Revisiting Brans--Dicke cosmology
in three dimensions:
exact solutions and physical implications}

\author{S. M. M. Rasouli,
J. Marto and P. Moniz}

\affil{Departamento de F\'{\i}sica,
Centro de Matem\'{a}tica e Aplica\c{c}\~oes (CMA-UBI),
Universidade da Beira Interior,
Rua Marqu\^es d'\'Avila e Bolama,
6200-001 Covilh\~a, Portugal}

\email{mrasouli@ubi.pt}

\begin{abstract}
\justifying
\vspace{4pt}

We present a unified analytical investigation
of $(2+1)$-dimensional Brans--Dicke (BD) cosmology,
emphasizing the interplay between spacetime
dimensionality, scalar-field dynamics, and the
physical interpretation of effective gravitational
sources.
We derive exact cosmological solutions in the
presence of a scalar potential and barotropic
matter and formulate two distinct effective-fluid
representations within the Jordan frame.
We establish exact relations among the
cosmological parameters, systematically analyze
all standard energy conditions for the individual
and combined matter and scalar sectors in both
representations, and identify the conditions
for accelerated expansion and physical admissibility.
We demonstrate that the equivalence of the
total-source energy conditions is structural
and independent of the particular cosmological
solutions.
We show that the conserved effective scalar
sector can undergo phantom-divide crossing
even in a decelerating universe, without
violating the total null energy condition.
We determine the crossing time analytically
and identify a normalization-independent
timescale ratio.
We establish the conditions for recovering
general relativity in the large-BD-coupling
limit, both with and without a scalar potential.
Through Kaluza--Klein compactification,
we derive explicit relations between the BD
coupling parameter and the scalar-potential
parameters.
Together with the geometrical interpretation
provided by modified BD theory, these results
motivate a novel inverse dimensional
reconstruction problem.

\end{abstract}

\vspace{4pt}

\justifying

\section{Introduction}
\vspace{4pt}

Understanding the fundamental nature of gravity
and its possible extensions beyond general
relativity (GR) remains a central challenge in
theoretical physics, with important implications
for quantum gravity phenomenology
\cite{alves2025white}.
The dimensionality of spacetime plays a fundamental
role in determining the geometrical structure and
dynamical content of a gravitational theory.
In this respect, gravity in $(2+1)$ dimensions
occupies a particularly interesting position.
In three dimensions, the Riemann tensor is entirely
determined by the Ricci tensor and the Ricci scalar.
Despite the absence of local propagating gravitational
degrees of freedom in three-dimensional GR, its global geometrical structure
can exhibit nontrivial features, including conical
geometries \cite{deser1984three}, constant-curvature
configurations \cite{DeserJackiw1984}, and BTZ
black holes \cite{banados1992black}.
This distinctive structure provides an opportunity
to investigate fundamental gravitational phenomena
without the complications associated with
propagating tensor modes.

Several developments have established
three-dimensional gravity as an important
framework for addressing fundamental questions
in gravitational physics~\cite{garcia2017exact,barnich2018geometric,feng2026noether}.

Prominent examples include the Chern--Simons
formulation of GR and its generalizations~\cite{Witten1988,jackiw2003chern,ma2024ads3,parra2025classical,borsten2025three},
the quantization of lower-dimensional spacetimes
\cite{carlip2005quantum,dupuis2025origin,canepa2026double}, the microscopic
interpretation of black-hole entropy
\cite{strominger1998black,carlip1998black},
and holographic entanglement entropy
\cite{maxfield2015entanglement}.
These developments illustrate how a reduction
in spacetime dimensionality can expose structural
properties of gravity that are considerably
more difficult to isolate in higher dimensions.

From a cosmological perspective, the presence
of matter introduces a further level of
physical interest.
Homogeneous and isotropic three-dimensional
universes, exact solutions involving perfect
fluids and scalar fields, and the gravitational
properties of lower-dimensional matter
configurations have been investigated in
Refs.~\cite{Barrow1986,Cornish1991,kaya2024self,maluf2024nonsingular,cimaglia2024cosmologies}.
Holographic entropy bounds and holographic
entanglement entropy have also been investigated
in three-dimensional cosmological settings
\cite{WangAbdalla1999,noumi2025holographic}.
Such investigations demonstrate that
three-dimensional cosmology constitutes
a meaningful theoretical framework in its
own right, rather than merely a simplified
version of conventional four-dimensional
cosmology.

The distinctive dynamical structure of
three-dimensional GR
becomes particularly relevant when the
Einstein--Hilbert action is generalized.
For instance, topologically massive gravity
and new massive gravity illustrate how
modifications of the gravitational action
can introduce propagating gravitational
modes that are absent in the corresponding
GR~\cite{deser2000topologically,
bergshoeff2009massive,kilicarslan2024solutions,deger2024minimal}.
Higher-curvature corrections to BTZ black holes
have also been investigated through dimensional
regularization of Einstein--Lovelock gravity
\cite{konoplya2020btz}.
Lower-dimensional extensions of GR therefore
offer a useful setting for examining the
physical consequences of additional
gravitational degrees of freedom and
distinguishing them from those associated
with spacetime geometry alone.

Among the various extensions of GR,
scalar--tensor theories
\cite{fujii2003scalar,Faraoni2004,lee2011constraints}
provide a particularly natural framework for
investigating this distinction.
In these theories, the gravitational
interaction is mediated by the metric
and one or more scalar degrees of freedom.
One of the simplest and most extensively
studied representatives of this class
is Brans--Dicke (BD) theory
\cite{BransDicke1961,Faraoni2004,rasouli2021geodesic,
sania2023cosmic,santhi2025cosmological}.
Its cosmological applications encompass
a wide range of phenomena, including
accelerated expansion, evolving gravitational
couplings, and scalar-field-driven
cosmological dynamics
\cite{torres2002quintessence,sen2003self,rasouli2016gravity,
ciftci2018perfect,leon2020stability,ildes2023analytic}.

In three spacetime dimensions, however,
the introduction of a BD scalar field
has a significance that extends beyond
the conventional motivations for modifying GR.
It allows one to examine the cosmological
influence of a gravitational scalar degree
of freedom in the absence of the local
tensor modes of GR.
Furthermore, the dimensional dependence
of the gravitational and scalar-field
equations modifies the relationship
between matter, curvature, and cosmic
expansion.
Consequently, conclusions established
within four-dimensional BD cosmology
cannot, in general, be transferred
directly to its three-dimensional
counterpart.

Previous investigations of BD gravity
in $(2+1)$ dimensions have addressed
its weak-field behaviour
\cite{Barrow1986}, as well as homogeneous
and isotropic cosmological models in
vacuum and in the presence of matter
\cite{doPrado2010,doPrado2016}.
These studies have provided valuable
insights into the contribution of the
BD scalar field to cosmic expansion.
Nevertheless, the relationship between
the mathematical structure of exact
solutions and the physical interpretation
of their effective gravitational sources
deserves further investigation,
particularly when both ordinary matter
and a scalar potential are present.

An important conceptual issue in this
context concerns the distinction between
the dynamics of spacetime and the
description of the sources responsible
for those dynamics.
In scalar--tensor gravity, the nonminimal
coupling permits different effective
energy--momentum descriptions of the
gravitational scalar field
\cite{Faraoni2004,faraoni2019two}.
Although such descriptions may represent
the same spacetime evolution, the
physical quantities attributed to
the individual effective components
need not coincide.
This raises the question of which
properties characterize the underlying
cosmological geometry and which depend
on the adopted decomposition of the
gravitational field equations.

This question is particularly relevant
to the interpretation of energy conditions~\cite{rasouli2010energy,mehta2026thermodynamics},
effective equations of state, and
phantom-like behaviour.
In conventional cosmological discussions,
these notions are frequently associated
with particular expansion histories.
In a nonminimally coupled theory,
however, their interpretation requires
careful consideration of how the
effective gravitational sources are defined.
A comparative investigation within a
single conformal frame is therefore
desirable, since it avoids introducing
additional differences associated with
conformal transformations.

The present work is motivated by the
need to develop such an investigation
within three-dimensional BD cosmology.
Rather than restricting our attention
to a particular matter source or
prescribing the scalar potential
independently of the cosmological
evolution, we employ an analytical
framework in which the relevant
parameters are related through the
gravitational field equations.
Exact power-law solutions provide
the basis for this analysis, allowing
the mathematical consistency and
physical restrictions of the
cosmological models to be examined
within a common parametrization.

Our principal objective is to clarify
the extent to which the physical
interpretation of BD cosmology depends
on spacetime dimensionality and on
the representation of its effective
gravitational sources.
Particular attention is devoted to
the distinction between regular and
exceptional solution branches, the
conservation properties of the
effective scalar sector, and the
physical restrictions imposed by
energy conditions.
The recovery of GR
constitutes a complementary aspect
of this investigation, especially
in view of the subtleties associated
with the large-coupling limit of
BD theory
\cite{faraoni1998omega,faraoni1999illusions,
faraoni2019two}.

A further motivation for studying
lower-dimensional scalar--tensor gravity
arises from its connection with
higher-dimensional gravitational theories.
In the conventional Kaluza--Klein (KK)
approach, the extra spatial dimensions
are assumed to be compactified~\cite{kaluza1921unitatsproblem,
klein1926quantentheorie}.
Within this framework, dimensional reduction
of higher-dimensional GR provides
a geometrical route to BD-type
gravitational actions~\cite{Faraoni2004}.
Multidimensional cosmological models involving
scalar fields, perfect fluids, and the
compactification of internal spaces have
also been extensively investigated
\cite{zhuk1996integrable,gunther1998multidimensional}.


By contrast, modern extensions of KK theory
\cite{wesson1999space,rippl1995d,rasouli2009quantum}
allow for large or even noncompact extra
dimensions, whose geometry can give rise
to effective matter sources in the
lower-dimensional spacetime
\cite{overduin1997kaluza,de2001equivalence,
wesson2007space,doroud2009class}.
This idea, originally developed within
the framework of higher-dimensional GR,
has subsequently been extended to
gravitational theories involving both
minimally and nonminimally coupled
scalar fields~\cite{rasouli2020late,
rasouli2022geodesic,rasouli2023noncompactified}.
A particular realization involving a
nonminimally coupled scalar field is
modified Brans--Dicke theory (MBDT)
\cite{rasouli2014modified},
in which both effective matter sources
and scalar self-interaction potentials
can emerge geometrically from
higher-dimensional BD gravity.
Considering these two complementary
approaches within the same investigation
allows us to explore distinct geometrical
origins of effective scalar--tensor dynamics.


By combining these analytical and geometrical
perspectives, the present work provides
a unified framework for investigating
three-dimensional BD cosmology.
The dimensional correspondences also
motivate an inverse dimensional
reconstruction problem, in which
lower-dimensional cosmological solutions,
rather than a prescribed higher-dimensional
geometry, provide the starting point
for further investigation.

The remainder of this paper is
organized as follows.
In Sec.~\ref{exact_solutions}, we establish the field
equations governing three-dimensional
BD cosmology.
In Sec.~\ref{power_law}, we obtain exact power-law
solutions and examine the corresponding
exceptional branches.
Sections~\ref{Formulation_I} and \ref{Formulation_II} are devoted to
two effective energy--momentum
formulations within the Jordan frame
and their physical and cosmological
implications.
In Sec.~\ref{large_omega}, we investigate the
large-$\omega$ limit in the presence
and absence of a scalar potential.
Section~\ref{KK_BD} examines the dimensional
correspondences associated with
KK theory and MBDT.
Finally, in Sec.~\ref{Concl}, we present
our conclusions and discuss
prospects for further investigation.

\section{Field equations of three-dimensional Brans--Dicke cosmology}
\label{exact_solutions}
\vspace{4pt}

We consider BD gravity in a three-dimensional spacetime, described by the action
\begin{equation}\label{BD_action}
I=\frac{1}{2\kappa_3}
\int d^3x\,\sqrt{-g}
\left[
\phi R^{(3)}-\frac{\omega}{\phi}
(\nabla\phi)^2-V(\phi)
\right]+I_{\rm m},
\end{equation}
where $\kappa_3$ is  the gravitational coupling constant, $ R^{(3)}$ is the Ricci scalar in three spacetime dimensions\footnote{For notational simplicity, dimensional
superscripts and subscripts are omitted hereafter,
unless explicitly required.}, $\phi$ denotes the BD scalar field, $\omega$ is the dimensionless BD parameter, and $V(\phi)$ represents the scalar field potential. 
The ordinary matter sector is described by the action
$I_{\rm m}$, which has no explicit
dependence on the BD scalar field $\phi$. Throughout this work, we adopt units in which
the three-dimensional gravitational coupling
constant is set to unity, $\kappa_3=1$.

Variation of the action~\eqref{BD_action} with respect to the metric yields the gravitational field equations
\begin{align}\label{BD_field_equations}
G_{\mu\nu}
={}&\frac{T_{\mu\nu}^{(m)}}{\phi}
+\frac{\omega}{\phi^2}
\left[
\nabla_\mu\phi\nabla_\nu\phi
-\frac{1}{2}g_{\mu\nu}(\nabla\phi)^2
\right]
\nonumber\\
&+\frac{1}{\phi}
\left[
\nabla_\mu\nabla_\nu\phi
-g_{\mu\nu}\Box\phi
\right]
-\frac{V(\phi)}{2\phi}g_{\mu\nu}.
\end{align}
Here, $G_{\mu\nu}$ is the three-dimensional Einstein tensor, $T_{\mu\nu}^{(m)}$ is 
the energy-momentum tensor (EMT) associated with the ordinary matter, and $\Box\equiv\nabla_\mu\nabla^\mu$ denotes 
the covariant d'Alembertian operator.

Combining the scalar-field variation of the
action with the trace of the gravitational
field equations, we obtain
\begin{equation}\label{BD_scalar_equation}
(\omega+2)\Box\phi
=T^{(m)}
+\frac{\phi}{2}\frac{dV}{d\phi}
-\frac{3}{2}V(\phi),
\end{equation}
where $T^{(m)}=g^{\mu\nu}T_{\mu\nu}^{(m)}$
is the trace of the EMT associated with
ordinary matter.

We consider the ordinary matter sector as a perfect fluid, whose EMT is given by
\begin{equation}\label{perfect_fluid}
T_{\mu\nu}^{(\rm m)}
=(\rho_{\rm m}+p_{\rm m})u_\mu u_\nu+p_{\rm m}\,g_{\mu\nu},
\end{equation}
where $\rho_m$ and $p_m$ denote the energy
density and pressure, respectively, and $u^\mu$
is the fluid velocity, satisfying $u^\mu u_\mu=-1$. 
We assume a barotropic perfect fluid with a constant
EoS parameter $W_{\rm m}\equiv p_{\rm m}/\rho_{\rm m}$,
where the subscript ${\rm m}$ refers to ordinary
matter, not necessarily dust.
In the Jordan frame, ordinary matter is conserved separately, $\nabla_\mu T_{({\rm m})}^{\mu\nu}=0$.

To investigate homogeneous and isotropic cosmological solutions, we consider the spatially flat Friedmann--Lema\^{i}tre--Robertson--Walker (FLRW) metric
\begin{equation}\label{FLRW_metric}
ds^2=-dt^2+a^2(t)
\left(dr^2+r^2d\theta^2\right),
\end{equation}
where $a(t)$ is the cosmological scale factor and $t$ denotes cosmic time. By spatial homogeneity, the scalar field and the ordinary matter variables depend only on cosmic time.

Substituting the spatially flat FLRW metric into the
three-dimensional BD field equations~\eqref{BD_field_equations} and \eqref{BD_scalar_equation}, and
assuming a homogeneous scalar field and a perfect-fluid
matter source, we obtain the Friedmann equation as
\begin{equation}\label{3D_Friedmann}
H^2 =
\frac{\rho_{\rm  m}}{\phi}
+\frac{\omega}{2}
\left(\frac{\dot{\phi}}{\phi}\right)^2
-2H\frac{\dot{\phi}}{\phi}
+\frac{V(\phi)}{2\phi},
\end{equation}
where $H\equiv\dot{a}/a$ is the Hubble
parameter, and an overdot denotes
differentiation with respect to cosmic time.

The spatial components of the gravitational field
equations yield the corresponding acceleration equation,
\begin{equation}\label{3D_acceleration}
\dot{H}+H^2 =
-\frac{p_{\rm m}}{\phi}
-\frac{\omega}{2}
\left(\frac{\dot{\phi}}{\phi}\right)^2
-\frac{\ddot{\phi}}{\phi}
-H\frac{\dot{\phi}}{\phi}
+\frac{V(\phi)}{2\phi}.
\end{equation}

Furthermore, the evolution of the BD scalar field is governed
by the Klein--Gordon (KG) equation,
\begin{equation}\label{3D_scalar}
\ddot{\phi}+2H\dot{\phi}
=
\frac{1}{\omega+2}
\left[(\rho_{\rm m}-2p_{\rm m})
-\frac{\phi}{2}\frac{dV(\phi)}{d\phi}
+\frac{3}{2}V(\phi)
\right],
\end{equation}
where $\omega\neq-2$. The factor $2H\dot{\phi}$
reflects the Hubble damping term in a spacetime
with two spatial dimensions.

Since the ordinary matter sector is minimally coupled to
the metric, its EMT is
covariantly conserved. Consequently, the continuity
equation takes the form
\begin{equation}\label{3D_continuity}
\dot{\rho}_{\rm m}+2H(\rho_{\rm m}+p_{\rm m})=0.
\end{equation}

Equations~\eqref{3D_Friedmann}--
\eqref{3D_continuity} constitute the cosmological
field equations of the three-dimensional
BD cosmology. Together with a prescribed
EoS parameter and scalar-field potential,
they provide the basis for the exact solutions
investigated in the following analysis.

\section{Exact power-law cosmological solutions}
\label{power_law}
\vspace{4pt}

In this section, we obtain exact solutions for the
3D BD field equations in the presence of a
barotropic perfect fluid and a scalar potential.

It is important to note that the cosmological 
equations~\eqref{3D_Friedmann}-\eqref{3D_continuity} are 
not all independent. Concretely, due to the contracted Bianchi identity and the minimal
coupling of ordinary matter, only three of these
four equations are independent. In particular, for a nonconstant BD field,
the KG equation can be derived from the
two gravitational field equations and the
matter conservation equation.
Consequently, the solutions must satisfy
a consistent set of independent constraints rather
than four unrelated differential equations.

Let us consider the
power-law ansatz
\begin{equation}\label{power_law_ansatz}
a(t)=a_0t^A,\qquad \phi(t)=\phi_0t^B,\qquad
V(\phi)=V_0\phi^n,
\end{equation}
where $a_0$, $\phi_0$, $A$, $B$, $V_0$ and $n$
are real constants, with $a_0>0$ and
$\phi_0>0$. We restrict our attention to
expanding cosmological solutions by imposing
$A>0$, while $B$, $V_0$, and $n$ are not
assumed to be positive. Furthermore, we first consider the general 
values of the parameters B and $\omega$. Exact solutions for specific values of these 
parameters, i.e., $B=0,2$ and $\omega=-2$, are discussed in the subsection below.

At this stage, our purpose is to classify the exact
background solutions of the BD field equations,
without imposing the positivity of the scalar
kinetic coefficient in the Einstein frame~\cite{velasquez2024jordan}.
Accordingly, both branches $\omega>-2$ and
$\omega<-2$ are retained in the general mathematical
analysis.
For $\phi>0$, however, the positivity of the
Einstein-frame scalar kinetic coefficient in
$(2+1)$ dimensions requires $\omega>-2$.
The branch $\omega<-2$ is therefore associated
with a ghostlike scalar degree of freedom.
Its inclusion in the mathematical classification
should not be interpreted as an endorsement of
its physical viability.

As shown below, matching the temporal dependence of the matter
and potential contributions yields two algebraic
relations among $A$, $B$, $W_{\rm m}$, and $n$.
The remaining algebraic conditions determine the
normalized matter and potential amplitudes.
Thus, the generic power-law solutions can be
parametrized by $A$, $B$, and $\omega$.

Integrating the continuity equation~\eqref{3D_continuity} gives
\begin{equation}\label{density_scaling}
\rho_{\rm m}(t)=\bar{\rho}_{_0}\, a^{-2(1+W_{\rm m})}
       =\rho_{_0}\, t^{-2A(1+W_{\rm m})},
\end{equation}
where $\bar{\rho}_{_0}$ is an integration constant
and $\rho_{_0}\equiv \bar{\rho}_{_0}\, a_0^{-2(1+W_{\rm m})}$
denotes the rescaled matter-density amplitude.

Substituting Eqs.~\eqref{power_law_ansatz}
and~\eqref{density_scaling} into the Friedmann equation~\eqref{3D_Friedmann}, we require the
nonvanishing matter and potential contributions
to have the same temporal scaling as the
geometric terms.
This excludes special configurations in which
the matter and potential contributions cancel
each other exactly.
We thus obtain

\begin{equation}\label{reconstructed_indices}
W_{\rm m}=\frac{2(1-A)-B}{2A},
\qquad
n=\frac{B-2}{B}.
\end{equation}
These relations express the EoS parameter $W_{\rm m}$ and the potential exponent in terms of
the two independent exponents $A$ and $B$.

Substituting Eqs.~\eqref{power_law_ansatz} and~\eqref{density_scaling} into the Friedmann,
acceleration, and scalar-field equations~\eqref{3D_Friedmann}-\eqref{3D_continuity},
respectively, and imposing the scaling
relations~\eqref{reconstructed_indices}, all terms in each equation
acquire a common time dependence.
Factoring out the corresponding nonvanishing
powers of $t$, we obtain the following
algebraic system:
\begin{align}
A^2
&=M+\frac{\omega}{2}B^2-2AB+\frac{U}{2},
\label{algebraic_friedmann}\\
A(A-1)
&=-W_{\rm m}M-\frac{\omega}{2}B^2
  -B(B-1)-AB+\frac{U}{2},
\label{algebraic_acceleration}\\
(\omega+2)\left[B(B-1)+2AB\right]
&=(1-2W_{\rm m})M+\frac{3-n}{2}U,
\label{algebraic_scalar}
\end{align}
 where $M\equiv\rho_0/\phi_0$ and
$U\equiv V_0\phi_0^{n-1}$ denote the
normalized matter and potential amplitudes,
respectively.

Solving Eqs.~\eqref{algebraic_friedmann} and~\eqref{algebraic_acceleration} simultaneously
for the normalized amplitudes $M$ and $U$, and using the
scaling relations~\eqref{reconstructed_indices}, we obtain
\begin{equation}\label{matter_amplitude}
M=\frac{2A}{2-B}
\left[
A+B(A+1)-(1+\omega)B^2
\right],
\end{equation}
and
\begin{equation}\label{potential_amplitude}
U=\frac{B}{2-B}
\left[
2A(2-3A)
+\omega B(4A+B-2)
\right].
\end{equation}

Substituting the expressions for $W_{\rm m}$ and $n$
from Eq.~\eqref{reconstructed_indices}, together with those for $M$
and $U$ from Eqs.~\eqref{matter_amplitude} and~\eqref{potential_amplitude}, 
into equation~\eqref{algebraic_scalar}, we find that this equation is identically satisfied.
Therefore, within the nondegenerate
power-law branch, the KG equation
imposes no additional algebraic constraint.

In summary, the exact power-law cosmological
solutions can be expressed as
\begin{eqnarray}\nonumber
a(t)&=&a_0t^A,\hspace{20mm} \phi(t)=\phi_0t^B,\qquad \rho_{\rm m}(t)=\phi_0 M\,t^{B-2},\\\nonumber\\
p_{\rm m}(t)&=&W_{\rm m}\phi_0 M\,t^{B-2},\qquad V(\phi)=\phi_0^{1-n}U\,\phi^n,
\label{complete_power_law_solution}
\end{eqnarray}

Here, $M$, $U$, $W_{\rm m}$, and $n$ are not
independent parameters; they are determined
in terms of the two independent exponents
$A$ and $B$ and the BD coupling
parameter $\omega$ through Eqs.~\eqref{reconstructed_indices},
\eqref{matter_amplitude} and~\eqref{potential_amplitude}.
Alternatively, one may adopt $n$, $W_m$, and
$\omega$ as independent parameters.
In this parametrization, Eq.~\eqref{reconstructed_indices} yields
$B=2/(1-n)$ and $A=n/[(n-1)(1+W_m)]$,
provided that $n\neq1$ and $W_m\neq-1$.
This choice is particularly useful when the
potential exponent and the EoS of ordinary
matter are specified a priori.

It is important to note that the 
solutions~\eqref{complete_power_law_solution} correspond to the generic
power-law branch, characterized by
$B\neq 0,2$ and $\omega\neq -2$.
The exceptional cases associated with
these particular parameter values are investigated
separately in the following subsection.

\subsection{Exceptional power-law branches
and degenerate Brans-Dicke coupling parameter}
\label{exceptional_branches}
\vspace{4pt}

We examine the exceptional cases $B=0,2$ and $\omega=-2$ directly using the gravitational
field equations~\eqref{3D_Friedmann} and~\eqref{3D_acceleration}, the ordinary matter conservation law~\eqref{3D_continuity}, and, where necessary,
the undivided KG equation~\eqref{BD_scalar_equation}.

Throughout this subsection, we retain the
expanding power-law ansatz~\eqref{power_law_ansatz}, with $A>0$
and $\phi_0>0$, a nonvanishing barotropic
matter component, and a monomial potential.


\subsubsection{Constant scalar field: The branch
\texorpdfstring{$B=0$}{B=0}}

For $B=0$, the scalar field is constant,
$\phi(t)=\phi_0$, and all its derivative terms
vanish. Substituting the power-law ansatz~\eqref{power_law_ansatz}
and the matter evolution~\eqref{density_scaling} into the
gravitational equations~\eqref{3D_Friedmann} and~\eqref{3D_acceleration}, with
$A>0$ and nonvanishing matter density,
requires $2A(1+W_m)=2$ and $V(\phi_0)=0$.
For the assumed monomial potential with
finite $n$ and $\phi_0>0$, the latter
condition implies $V_0=0$. We should note that the 
vanishing of the potential is a consequence
of the assumed power-law expansion, rather than
a general requirement of a constant BD scalar field.

The gravitational equations then give
$\rho_0/\phi_0=A^2$ and
$W_m=A^{-1}-1$. The scalar-field equation,
which must also be satisfied, imposes
$(1-2W_m)\rho_m=0$. Consequently, we obtain $W_m=1/2$ and $A=2/3$.
In summary, the resulting exact solutions are
\begin{equation}\label{zero_B}
a(t)=a_0t^{2/3},\qquad \phi(t)=\phi_0, \qquad V(\phi)=0, \qquad p_m(t)=\frac{\rho_m(t)}{2}=\frac{2\phi_0}{9t^2}.
\end{equation}

This constant-scalar solution exists for
arbitrary $\omega$ at the background level.
It corresponds to the standard spatially
flat radiation solution in two spatial
dimensions and has deceleration parameter
$q\equiv-a\ddot{a}/\dot{a}^{2}=1/2$.


\subsubsection{Quadratically evolving scalar: The branch \texorpdfstring{$B=2$}{B=2}}
\vspace{4pt}

For $B=2$, the scalar field evolves as
$\phi(t)=\phi_0t^2$. The temporal scaling
of the matter contribution, together with
the conservation equation~\eqref{3D_continuity}, requires
$W_m=-1$. For a nonvanishing monomial
potential, the corresponding scaling
condition gives $n=0$, so that
$V(\phi)=V_0$. Substitution into the gravitational
equations~\eqref{3D_Friedmann} and~\eqref{3D_acceleration} yields
\begin{equation}\label{Omega_U_B_2}
\omega=\frac{1}{4}{(3A-2)},\qquad U=2A^2+5A+2-2M,
\end{equation}
where $M=\rho_0/\phi_0$ and
$U=V_0/\phi_0$. Moreover, the KG equation
is identically satisfied and imposes
no additional constraint.

Thus, the corresponding exact solutions are
\begin{eqnarray}\nonumber
   a(t)&=&a_0t^A,\hspace{11mm}
\phi(t)=\phi_0t^2,\qquad p_m(t)=-\rho_m(t)=-M\phi_0,\\\nonumber\\ 
V(\phi)&=&V_0=\phi_0(2A^2+5A+2-2M).
\end{eqnarray}

Here $A>0$, while $M$ remains a free
amplitude. In particular, $A>0$ implies
$\omega>-1/2$. The expansion is
decelerating for $0<A<1$, coasting for
$A=1$, and accelerating for $A>1$.

Remarkably, although both the ordinary-matter
density and the scalar potential are constant,
the potential generates a time-dependent effective
cosmological term,
$\Lambda_V(t)\equiv V_0/(2\phi)\propto t^{-2}$
for $V_0\neq0$. 
The principal differences between this BD branch
and the corresponding GR vacuum-energy cosmology
with a positive net cosmological term are
summarized in Table~\ref{tab:BD-B2-GR}, where $G_{\rm eff}\propto\phi^{-1}$ denotes the
effective gravitational coupling entering the
cosmological field equations.

\begin{table}[!htbp]
\centering
\caption{Comparison of the BD branch $B=2$
with vacuum-energy cosmology in GR.}
\label{tab:BD-B2-GR}
\small
\renewcommand{\arraystretch}{1.6}
\begin{tabular}{lcc}
\hline
Quantity & BD in $3D$ with $B=2$ & GR in $3D$ with $\Lambda$ \\
\hline

EoS parameter of ordinary matter
& $W_{\rm m}=-1$
& $W_{\rm m}=-1$ \\

ordinary matter density
& $\rho_{\rm m}=M\phi_0={\rm constant}$
& Constant \\

ordinary matter pressure
& $p_{\rm m}=-\rho_{\rm m}$
& $p_{\rm m}=-\rho_{\rm m}$ \\

BD scalar field
& $\phi=\phi_0t^2$
& Absent \\

effective gravitational coupling
& $G_{\rm eff}\propto t^{-2}$
& Constant \\

cosmological term
& $\displaystyle \Lambda_V(t)
={V_0}/{(2\phi_0t^2)}$
& $\Lambda=\mathrm{const.}$ \\

Combined vacuum contribution
& $\displaystyle
{(2A^2+5A+2)}/{2t^2}$
& Constant \\

Scale factor
& $a(t)\propto t^A$
& $a(t)\propto e^{H_0t}$ \\

Deceleration parameter
& $q=A^{-1}-1$
& $q=-1$ \\

Expansion
& Decelerated, coasting, or accelerated
& Accelerated \\

\hline
\end{tabular}
\end{table}

\subsubsection{Degenerate scalar coupling: The case \texorpdfstring{$\omega=-2$}{\omega=-2}}
\vspace{4pt}

At $\omega=-2$, the KG equation~\eqref{BD_scalar_equation}
reduces to the algebraic constraint
$(1-2W_{\rm m})\rho_{\rm m}
+(3-n)V(\phi)/2=0$.
For $B\neq0,2$, Eqs.~\eqref{matter_amplitude} and~\eqref{potential_amplitude} yield
$M=2A(A+B)(B+1)/(2-B)$ and
$U=2B(A+B)(2-3A-B)/(2-B)$.
Using the scaling relations~\eqref{reconstructed_indices}, the algebraic
constraint $(1-2W_{\rm m})M+(3-n)U/2=0$
is identically satisfied. Thus, the KG equation
imposes no additional algebraic restriction.
The assumed nonvanishing ordinary-matter component
requires $B\neq-1,-A$.

At this degenerate coupling, the Einstein-frame
scalar kinetic coefficient vanishes. Hence, the
existence of exact background solutions does not
imply the existence of an independently propagating
scalar degree of freedom.


\subsubsection{Summary of Exceptional Branches}
\vspace{4pt}

The exceptional cases are summarized
in Table~\ref{exc_branches}.

\begin{table}[htbp]
\centering
\caption{Exceptional power-law branches
in $(2+1)$-dimensional BD
cosmology. The results assume $A>0$,
$\phi_0>0$, a nonzero ordinary-matter
component, and a monomial potential.
For $B=2$, $M$ remains a free amplitude.}
\label{exc_branches}
\small
\begin{tabular}{llll}
\hline
Case & Matter & Main result & Potential \\
\hline
$B=0$ &
$W_{\rm m}=1/2$ &
$A=2/3$ &
$V=0$ \\

$B=2$ &
$W_{\rm m}=-1$ &
$\omega=(3A-2)/4$ &
$V=V_0={\rm constant}$ \\

$\omega=-2$ &
Algebraically constrained &
Algebraic scalar equation &
Model-dependent \\
\hline
\end{tabular}
\end{table}

The analysis shows that singularities in the
generic algebraic parametrization do not
necessarily imply singular cosmological
solutions. In particular, the cases $B=0$
and $B=2$ admit distinct exact power-law
solutions that are not captured by formulas
involving $1/B$ or $1/(2-B)$.

These results clarify the exceptional cases
within the power-law ansatz and assumptions
adopted here. The effective energy densities
and equations of state for these solutions
must be evaluated directly rather than
inferred from expressions derived exclusively
for the generic branch.

\subsection{Effective energy–momentum descriptions: Conceptual framework}
\vspace{4pt}

In scalar–tensor theories of gravity, the interpretation of energy and momentum associated with the gravitational scalar field requires particular care. Unlike minimally coupled matter fields, the scalar degree of freedom contributes to the gravitational field equations through both its derivatives and its nonminimal coupling to spacetime curvature. Consequently, the field equations may admit different, but algebraically equivalent, rearrangements in which the scalar contributions are represented by an effective EMT. Such effective descriptions are useful for investigating cosmological evolution and the gravitational influence of the scalar field, although the resulting tensor need not possess all the properties of an independently conserved, minimally coupled matter source. The distinction between these interpretations, including their implications for energy conditions and conservation laws, has been examined extensively in the scalar–tensor literature, see, for instance~\cite{torres2002quintessence,sen2003self,Faraoni2004} and references therein.

A related but distinct issue concerns the Jordan
and Einstein frames. In the Jordan frame, the
ordinary matter action has no explicit dependence
on the BD scalar field. A suitable conformal
transformation recasts the gravitational action
into the Einstein--Hilbert form. For a regular
transformation and a positive scalar kinetic
coefficient, the BD scalar can also be redefined
as a canonical scalar field. In the resulting Einstein frame, the scalar field generally couples directly to ordinary matter, altering the separate conservation properties of the EMT associated with the ordinary matter. Although these formulations are connected mathematically, the identification of physical observables and the interpretation of the two frames have been subjects of continuing discussion~\cite{Faraoni2004}. Importantly, expressing the Jordan-frame equations in an Einstein-like form (that will be investigated in Section \ref{Formulation_II}) does not, by itself, constitute a transformation to the Einstein conformal frame.

These considerations are also relevant to BD gravity in three spacetime dimensions, where the dimensional dependence of the field equations modifies the scalar contributions to the effective cosmological energy density and pressure. In the present work, we remain entirely within the Jordan frame and examine two effective descriptions of the scalar sector, emphasizing their definitions and cosmological interpretations in a $(2+1)$-dimensional setting. The following sections introduce these descriptions and their corresponding effective fluid variables, drawing on established approaches in the scalar–tensor literature. A detailed investigation of the conformally related
Einstein frame and its physical interpretation lies
beyond the scope of the present study.

In the following two sections, we examine two
effective energy--momentum formulations within
the Jordan frame, focusing on their definitions,
conservation properties, and cosmological implications
for the exact power-law solutions obtained above.

\section{Effective energy–momentum description: Formulation~I}
\label{Formulation_I}
\vspace{4pt}

The first formulation is algebraically analogous
to the mixed approach discussed by Faraoni~\cite{Faraoni2004},
adapted here to $(2+1)$-dimensional BD gravity.
The scalar-field contributions to the Jordan-frame
gravitational field equations are collected into
an effective EMT, which does not generally satisfy
a separate conservation law. This decomposition
provides a fluid-like description of the BD scalar
without introducing an additional matter component.


\subsection{Effective scalar-fluid variables and conservation properties}
\vspace{4pt}

In this subsection, we derive the effective energy density, pressure,
and EoS parameter of the BD scalar sector within Formulation~I and
examine its conservation properties. We then apply these results to
the exact power-law solutions obtained in Section~\ref{power_law}.

In this representation, equation~\eqref{BD_field_equations} is rewritten as
\begin{equation}
G_{\mu\nu}
=
\frac{1}{\phi}
\left[
T_{\mu\nu}^{(m)}
+
T_{\mu\nu}^{(\phi)}
\right],
\end{equation}
where the effective EMT
associated with the BD scalar field
is defined by
\begin{equation}
\begin{aligned}
T_{\mu\nu}^{(\phi)}
\equiv{}&
\frac{\omega}{\phi}
\left(
\nabla_\mu\phi\nabla_\nu\phi
-\frac{1}{2}g_{\mu\nu}
\nabla_\alpha\phi\nabla^\alpha\phi
\right)
\\
&+\nabla_\mu\nabla_\nu\phi
-g_{\mu\nu}\Box\phi
-\frac{1}{2}g_{\mu\nu}V(\phi).
\end{aligned}
\label{BD_scalar_EMT}
\end{equation}

For the spatially flat three-dimensional FLRW geometry, the Friedmann and acceleration equations~\eqref{3D_Friedmann} and~\eqref{3D_acceleration} can be written as
\begin{align}
H^2 &= \frac{1}{\phi}
       \left(\rho_{\rm m}+\rho_\phi\right),
       \label{effective_friedmann}\\
\dot H+H^2 &=
-\frac{1}{\phi}
       \left(p_{\rm m}+p_\phi\right),
       \label{effective_acceleration}
\end{align}
where the effective energy density and pressure associated with the scalar field
are defined by
\begin{align}
\rho_\phi &\equiv
\frac{\omega}{2}\frac{\dot\phi^2}{\phi}
-2H\dot\phi+\frac{V(\phi)}{2}
,
\label{scalar_density_definition}\\\nonumber\\
p_\phi &\equiv
\frac{\omega}{2}\frac{\dot\phi^2}{\phi}
+\ddot\phi+H\dot\phi-\frac{V(\phi)}{2}.
\label{scalar_pressure_definition}
\end{align}
These expressions differ from their four-dimensional
counterparts owing to the dimensional dependence of
the BD field equations. In particular, the coefficients
of the terms proportional to $H\dot\phi$ depend on
the number of spatial dimensions.

It is important to emphasize that the effective BD fluid $ T_{\mu\nu}^{(\phi)}$
does not, in general, satisfy an independent conservation
equation, i.e., $\nabla^\mu T_{\mu\nu}^{(\phi)}\neq 0$. Concretely, differentiating the effective Friedmann
equation and combining it with the acceleration equation and
the conservation law for ordinary matter
yields
\begin{equation}
\dot{\rho}_{\phi}
+2H(\rho_{\phi}+p_{\phi})
=-\frac{\dot G_{\mathrm{eff}}}{G_{\mathrm{eff}}}
(\rho+\rho_\phi)=
\dot{\phi}H^2, \qquad G_{\mathrm{eff}}\propto\phi^{-1}.
\label{scalar_effective_nonconservation}
\end{equation}
The nonvanishing source term reflects the evolution of the
BD scalar field in the Jordan frame, without
violating the covariant conservation of ordinary matter.
For a constant scalar field, the standard source-free
conservation equation is recovered.

For the exact power-law solutions~\eqref{complete_power_law_solution}, both effective 
quantities~\eqref{scalar_density_definition} and~\eqref{scalar_pressure_definition}
exhibit the same temporal scaling,
\begin{equation}\label{scalar_effective_scaling}
\rho_\phi(t)=\rho_\phi^{(0)}t^{B-2},
\qquad
p_\phi(t)=p_\phi^{(0)}t^{B-2},
\end{equation}
with constant amplitudes
\begin{align}
\rho_\phi^{(0)}
&\equiv\phi_0(A^2-M)
=\frac{1}{2}\phi_0\left(\omega B^2-4AB+U\right),
\label{scalar_density_amplitude}\\\nonumber\\
p_\phi^{(0)}
&\equiv \phi_0\left[A(1-A)-W_{\rm m}M\right]=\frac{1}{2}\phi_0\left[
(\omega+2)B^2+2B(A-1)-U
\right].
\label{scalar_pressure_amplitude}
\end{align}
The equivalence of the two expressions
for each amplitude follows from the algebraic field equations
satisfied by the exact solutions.

Consequently, whenever $\rho_\phi^{(0)}\neq0$, the effective
EoS parameter associated with the BD scalar field is
time-independent and takes the form
\begin{equation}\label{scalar_effective_eos}
W_\phi\equiv\frac{p_\phi}{\rho_\phi}
=\frac{(\omega+2)B^2+2B(A-1)-U}
{\omega B^2-4AB+U}=\frac{A(1-A)-W_{\rm m}M}{A^2-M}.
\end{equation}

Thus, within our power-law family of solutions, the scalar sector admits
a constant EoS parameter associated with the scalar field, determined
by the parameters of the cosmological solution. 

Substituting the exact power-law expressions
into the equation~\eqref{scalar_effective_nonconservation}, the common time-dependent
factor cancels, yielding
\begin{equation}\label{powerlaw_scalar_balance}
(B-2)\rho_\phi^{(0)}
+2A\left(\rho_\phi^{(0)}+p_\phi^{(0)}\right)
=
\phi_0BA^2.
\end{equation}
This identity provides a consistency check
of the exact power-law solutions. In particular,
it shows explicitly how the effective scalar-sector
balance law is realized within the solutions obtained
here, without requiring the effective scalar fluid
to be separately conserved.

\subsection{Density parameters, the corresponding physical admissibility and accelerated expansion}
\label{3D_density_parameters}
\vspace{4pt}

In this subsection, we examine the physical admissibility
of the exact power-law solutions, the relations among the
density and EoS parameters, and the conditions for
accelerated expansion.

We first investigate the restrictions on the
BD coupling parameter arising from the
simultaneous positivity of the energy densities associated with the ordinary-matter
and scalar field, $\rho_m>0$ and $\rho_\phi>0$.
Throughout this analysis, we consider the
regular expanding power-law family with
$A>0$, $\phi_0>0$, $t>0$, $B\neq0,2$,
and $\omega\neq-2$. Using the definitions of $M$, $U$, and Eq.~\eqref{scalar_density_amplitude}, the positivity requirements reduce to $0<M<A^2$. To express these conditions
directly in terms of the BD coupling parameter,
let us introduce the two critical values
\begin{equation}\label{critical_omega}
\omega_{\rm m}
\equiv
\frac{A+B(A+1)}{B^2}-1,\qquad
\omega_\phi
\equiv
\frac{3A+2}{2B}-1.
\end{equation}
The relevant density coefficients can then be
written in the compact forms
\begin{equation}\label{density_omega_forms}
M
=
\frac{2AB^2}{2-B}
(\omega_{\rm m}-\omega),\qquad
A^2-M
=
\frac{2AB^2}{2-B}
(\omega-\omega_\phi),
\end{equation}
where we used equations~\eqref{matter_amplitude} and~\eqref{critical_omega}.

Since the common prefactor changes sign at $B=2$,
the simultaneous positivity conditions lead to
two distinct admissible intervals. For $B<2$,
with $B\neq0$, one obtains
\begin{equation}\label{omega_B_less_2}
\frac{3A+2}{2B}-1
<
\omega
<
\frac{A+B(A+1)}{B^2}-1.
\end{equation}
For $B>2$, the inequalities are reversed,
yielding
\begin{equation}\label{omega_B_greater_2}
\frac{A+B(A+1)}{B^2}-1
<
\omega
<
\frac{3A+2}{2B}-1.
\end{equation}

The consistency of these intervals follows
immediately from
\begin{equation}\label{omega_interval_consistency}
\omega_{\rm m}-\omega_\phi
=
\frac{A(2-B)}{2B^2},
\end{equation}
where we used equation~~\eqref{critical_omega}.
For an expanding solution, the right-hand side of equation~\eqref{omega_interval_consistency}
is positive when $B<2$ and negative when $B>2$.
Hence, the lower and upper bounds in
Eqs.~\eqref{omega_B_less_2} and
\eqref{omega_B_greater_2} are correctly
ordered, and both intervals are nonempty.

A further physical interpretation follows
from the scaling relation~\eqref{reconstructed_indices}, which gives
$1+W_m=(2-B)/(2A)$.
For $A>0$, the conditions $B<2$ and $B>2$
correspond to $W_m>-1$ and $W_m<-1$,
respectively.
Thus, the two admissible coupling intervals
distinguish the non-phantom and phantom
branches of the ordinary matter sector.
In particular, imposing a non-phantom
matter sector selects the $B<2$ branch
without restricting the sign of $B$.

It should be emphasized that these bounds are
derived from the positivity of the effective
Jordan-frame scalar density, rather than from
a fundamental positivity theorem for the
BD scalar field. They therefore identify
physically motivated subregions of the regular
solution space, not universal restrictions on
the theory.

For an expanding universe ($A>0$) with non-negative-pressure
matter ($W_m\geq0$), the scaling relation
\eqref{reconstructed_indices} implies $B\leq2-2A$.
Consequently, accelerated power-law expansion ($A>1$)
requires $B<0$, corresponding to a decreasing BD scalar
field and an increasing effective gravitational coupling,
$G_{\rm eff}\propto\phi^{-1}$.


For an expanding cosmological solution with
$H\neq0$ and $\phi>0$, we introduce the
dimensionless density parameters
\begin{equation}
\Omega_{\rm m}
\equiv
\frac{\rho_{\rm m}}{\phi H^2},
\qquad
\Omega_\phi
\equiv
\frac{\rho_\phi}{\phi H^2}.
\label{3D_omega_definitions}
\end{equation}

Dividing Eq.~\eqref{effective_friedmann}
by $H^2$, we obtain
\begin{equation}\label{3D_density_sum}
\Omega_{\rm m}+\Omega_\phi=1.
\end{equation}
This relation is an exact consequence of the
spatially flat effective Friedmann equation.
It is not an observational assumption.

Although Eq.~\eqref{3D_density_sum} resembles
the familiar flat-universe relation in four
spacetime dimensions, the normalization of the
critical density depends on the number of the space-time dimensions.
In the present normalization, the effective
critical density is $\rho_{\mathrm{crit}}\equiv
\phi H^2.$
Thus, the quantities in
Eq.~\eqref{3D_omega_definitions}
must be interpreted within the present
three-dimensional gravitational framework,
rather than identified directly with
four-dimensional observational density parameters.

Substituting the corresponding expressions from \eqref{complete_power_law_solution} into equations~\eqref{3D_omega_definitions} yields
\begin{align}\label{3D_Omega_m_derivation}
\Omega_{\rm m}
=
\frac{\rho_0}{\phi_0A^2}=\frac{M}{A^2},\qquad \Omega_\phi
=
\frac{A^2-M}{A^2},
\end{align}
which show that both density parameters
remain constant throughout the cosmological
evolution. This property follows from the
identical temporal scaling of the energy
densities associated with the ordinary
matter and scalar-field and is not unique to
$(2+1)$-dimensional BD cosmology.
Analogous behavior may arise in
four-dimensional BD scaling solutions,
although the corresponding scaling relations
and dynamical constraints are dimension-dependent.
Consequently, the density ratio
$\rho_m/\rho_\phi=\Omega_m/\Omega_\phi
=M/(A^2-M)$ is also constant whenever
$A^2\neq M$. However, the constancy of this ratio should
not by itself be interpreted as a dynamical
solution to the cosmic coincidence problem,
since the stability and attractor properties
of the solutions have not yet been established.

Substituting \eqref{density_omega_forms} into Eqs.~\eqref{3D_Omega_m_derivation}, the density parameters
can be expressed as
\begin{equation}\label{3D_Omega_phi_critical}
\Omega_{\rm m}
=
\frac{2B^2}{A(2-B)}
\left(
\omega_{\rm m}-\omega
\right), 
\qquad 
\Omega_\phi
=
\frac{2B^2}{A(2-B)}
\left(
\omega-\omega_{\phi}
\right).
\end{equation}

Using Eq.~\eqref{3D_density_sum}, the
simultaneous positivity of the energy
densities is equivalent to
$0<\Omega_m<1$ and $0<\Omega_\phi<1$.
These conditions reproduce the previously
derived admissible intervals of the BD
coupling parameter, given by Eqs.~\eqref{omega_B_less_2} and~\eqref{omega_B_greater_2}, within the regular solution
family.

Now, we investigate the cosmological implications
of the effective scalar-fluid description,
focusing on the EoS parameters
and their relations to the density parameters and accelerated expansion.
Within the positive-density solution space,
we identify the conditions for non-phantom,
cosmological-constant-like, and phantom behavior,
and distinguish these regimes from the
acceleration criterion for the total effective
source.

Using expressions \eqref{3D_Omega_m_derivation} the EoS parameter associated with the scalar field~\eqref{scalar_effective_eos} can be written as

\begin{equation}\label{3D_wphi_Omega}
W_\phi
=
\frac{1-A}{A\Omega_\phi}
-
W_{\rm m}
\left(\frac{\Omega_{\rm m}}{\Omega_\phi}\right).
\end{equation}

This relation directly connects the EoS parameter associated with $\phi$ with EoS parameter of the ordinary matter fields and the density parameters. 

Using equations~\eqref{reconstructed_indices} and~\eqref{3D_density_sum}, equation~\eqref{3D_wphi_Omega} can be equivalently represented as
\begin{equation}
W_\phi+1
=
\frac{
2-(2-B)\Omega_{\rm m}
}{
2A\Omega_\phi
}.
\label{3D_wphi_plus_one}
\end{equation}

For $A>0$ and $\Omega_\phi>0$, the sign
of $W_\phi+1$ is determined by the
numerator of Eq.~\eqref{3D_wphi_plus_one}. Consequently,
\begin{equation}
\begin{cases}
W_\phi>-1, & (2-B)\Omega_m<2,\\
W_\phi=-1, & (2-B)\Omega_m=2,\\
W_\phi<-1, & (2-B)\Omega_m>2.
\end{cases}
\end{equation}
Within the positive-density solution family
($0<\Omega_m<1$), the numerator of
Eq.~\eqref{3D_wphi_plus_one} is necessarily positive for
$B>0$. Hence, effective phantom behavior
of the scalar sector can arise only for
$B<0$. Nevertheless, an effective phantom
EoS in this representation
does not by itself establish the presence
of a propagating ghost degree of freedom.

In summary, the effective scalar-field
equation of state may exhibit
non-phantom, cosmological-constant-like,
or phantom behavior, depending on
the allowed parameter region.
Such behavior must be distinguished
from the fundamental kinetic stability
of the scalar degree of freedom.
These results also establish a consistent basis for comparing alternative
effective descriptions of the same
BD solutions, including
the formulation considered in the
following section.


We now examine the conditions for accelerated
expansion in terms of the effective EoS of
the combined ordinary-matter and BD scalar
sectors. Using the effective Friedmann and
acceleration equations, together with the
definitions of the density parameters, we obtain
\begin{equation}\label{Weff-q}
W_{\mathrm{eff}}
\equiv
\frac{p_{\rm m}+p_\phi}
{\rho_{\rm m}+\rho_\phi}
=
W_{\rm m}\Omega_{\rm m}
+
W_\phi\Omega_\phi
=
q
=
\frac{1}{A}-1.
\end{equation}
We should note that the equality $W_{\rm eff}=q$ follows directly from
the structure of the three-dimensional spatially flat
cosmological field equations, whereas the last equality
is specific to the power-law solutions. 

Consequently, for the expanding
power-law solutions,
\begin{equation}\label{acc_exp}
q<0
\quad\Longleftrightarrow\quad
W_{\rm eff}=W_{\rm m}\Omega_{\rm m}
+
W_\phi\Omega_\phi<0
\quad\Longleftrightarrow\quad
A>1.
\end{equation}

Therefore, accelerated expansion can be supported by
a sufficiently negative scalar-field pressure, even
when ordinary matter has nonnegative pressure.
More generally, in a $D$-dimensional spatially flat
FLRW spacetime,
the effective EoS is related to the deceleration
parameter by
\begin{equation}
W_{\rm eff}=\frac{2q-(D-3)}{D-1}.
\end{equation}
Consequently, accelerated expansion requires
$W_{\rm eff}<-(D-3)/(D-1)$, which reduces to
$W_{\rm eff}<0$ for $D=3$ and
$W_{\rm eff}<-1/3$ for $D=4$.
In particular, the exact equality $W_{\rm eff}=q$
in three spacetime dimensions provides a direct
connection between the effective EoS and the cosmic
expansion history. Since $q$ is a geometrical quantity
that can, in principle, be inferred from cosmological
observations, this connection is independent of the
conservation properties of the effective scalar sector.

\subsubsection{Pressureless ordinary matter as an illustrative case}
\vspace{4pt}

As an illustrative application of the preceding
general results, we consider the case of pressureless
matter ($W_{\rm m}=0$). The scaling relation then
reduces to $B=2(1-A)$, implying that accelerated
expansion ($A>1$) necessarily requires $B<0$.
Consequently, the BD scalar field decreases with
cosmic time, while the cosmological gravitational
coupling, $G_{\rm eff}\propto\phi^{-1}$, increases.

Substituting $W_{\rm m}=0$ into \eqref{3D_wphi_Omega} and using~\eqref{3D_density_sum}, 
we obtain $W_\phi+1
={
(1-A\Omega_{\rm m})
}/{
(A\Omega_\phi)
}$
For $A>0$ and $\Omega_\phi>0$, the scalar sector
exhibits non-phantom, cosmological-constant-like,
or phantom behavior according to whether
$\Omega_{\rm m}$ is smaller than, equal to,
or greater than $1/A$, respectively.

Thus, even for a fixed acceleration exponent $A>1$,
the  EoS parameter associated with the scalar-field depends on the
relative matter contribution rather than on
accelerated expansion alone.

\subsubsection{Effective gravitational coupling
and observational considerations}
\vspace{4pt}

For the exact power-law solutions
\eqref{complete_power_law_solution}, the effective
gravitational coupling satisfies
\begin{equation}
\frac{\dot{G}_{\rm eff}}{G_{\rm eff}}
=-\frac{\dot{\phi}}{\phi}
=-\frac{B}{t}
=-\frac{B}{A}H.
\end{equation}
Thus, positive and negative values of $B$ correspond
to decreasing and increasing gravitational couplings,
respectively.

Lunar laser ranging measurements provide stringent
constraints on the temporal variation of the locally
measured gravitational coupling in four-dimensional
gravity. Hofmann and M\"uller
\cite{HofmannMuller2018} obtained
$\dot{G}/G_0=(7.1\pm7.6)\times10^{-14}
\,\mathrm{yr}^{-1}$, while Biskupek et al.
\cite{Biskupek2021} reported the tighter constraint
$\dot{G}/G_0=(-5.0\pm9.6)\times10^{-15}
\,\mathrm{yr}^{-1}$.

The locally measured gravitational coupling need
not coincide with $G_{\rm eff}$. For instance,
in four-dimensional massless BD gravity,
$G_{\rm Cav}^{(4)}=(2\omega+4)/
[(2\omega+3)\phi_{\rm bg}]$, up to the
normalization convention \cite{Will2014},
where $\phi_{\rm bg}$ denotes the background
value of the scalar field. Applying local
observational constraints to the present model
requires a separate three-dimensional weak-field
analysis incorporating the scalar potential.

A useful dimensionless measure of the variation
of the effective gravitational coupling is
\begin{equation}
\epsilon_G\equiv
\left|\frac{\dot{G}_{\rm eff}}{HG_{\rm eff}}\right|
=\left|\frac{B}{A}\right|.
\end{equation}
The condition $\epsilon_G\ll1$ provides a
phenomenological criterion for selecting solutions
with a slowly varying gravitational coupling
relative to the expansion rate.

Furthermore, Eq.~\eqref{reconstructed_indices}
implies that $0<|B|\ll1$ corresponds to
$|n|\gg1$, with $|n|\to\infty$ as $|B|\to0$.
Hence, a small scalar-field exponent does not
necessarily imply a negligible contribution
of the scalar potential to the cosmological
dynamics.


\subsection{Energy conditions within Formulation~I}
\label{energy_conditions_I}
\vspace{4pt}

We now examine the energy conditions within
Formulation I for the ordinary-matter sector,
the effective BD scalar sector, and their
combined effective source.
Each sector is first investigated independently,
without imposing the previously derived
positivity constraints.
The resulting restrictions on the power-law
exponents and the BD coupling parameter
are summarized in the corresponding tables.

For a perfect fluid in $(2+1)$-dimensional spacetime,
with energy density $\rho$ and isotropic pressure $p$,
the standard algebraic energy conditions take the forms
\begin{align}
\mathrm{NEC}:&\qquad
\rho+p\geq 0,
\label{EC_NEC}\\
\mathrm{WEC}:&\qquad
\rho\geq 0,\quad \rho+p\geq 0,
\label{EC_WEC}\\
\mathrm{DEC}:&\qquad
\rho\geq 0,\quad \rho-p\geq 0,\quad
\rho+p\geq 0,
\label{EC_DEC}\\
\mathrm{SEC}:&\qquad
\rho+p\geq 0,\quad p\geq 0.
\label{EC_SEC}
\end{align}

The NEC, WEC, and DEC retain the same algebraic
forms as in four spacetime dimensions for an
isotropic perfect fluid. By contrast, the SEC is
dimension-dependent: whereas in four-dimensional
GR it requires
$\rho+p\geq 0$ and $\rho+3p\geq 0$,
in three dimensions the corresponding conditions
are $\rho+p\geq 0$ and $p\geq 0$.
This distinction follows from the dimension-dependent
trace-reversed Einstein equations.

Within Formulation~I, the energy density
and pressure associated with the scalar field are effective quantities defined through
a rearrangement of the gravitational field equations.
Accordingly, the conditions above are applied algebraically
to the effective sources specified by this viewpoint.
Their interpretation should not automatically be
identified with the geometrical focusing conditions
of the underlying scalar--tensor theory.

We restrict attention to the expanding, regular
power-law solutions given in Eq.~\eqref{complete_power_law_solution}, with
$A>0$, $\phi_0>0$, $t>0$, $B\neq 0,2$,
and $\omega\neq -2$. The analysis employs the
general solution relations derived in
Eqs.~\eqref{reconstructed_indices}, \eqref{matter_amplitude}--\eqref{complete_power_law_solution}, together with the
effective energy-density and pressure expressions
introduced in Formulation~I.

For convenience, we introduce the auxiliary
function
\begin{equation}\label{EC_F}
F(A,B,\omega)
\equiv A+B(A+1)-(1+\omega)B^2,
\end{equation}
in terms of which the normalized matter-density
amplitude given by Eq.~\eqref{matter_amplitude} becomes $M=2AF/(2-B)$.
This notation allows the energy-condition
constraints to be expressed compactly
in the following tables.
Since $F$ depends explicitly on $\omega$,
the corresponding sign constraints may
also yield admissible bounds on the BD
coupling parameter.

Importantly, we do not impose the simultaneous
positivity of the energy density requirements, nor the
corresponding admissible intervals of the BD
coupling parameter obtained in Eqs.~\eqref{omega_B_less_2} and~\eqref{omega_B_greater_2}.
Instead, each energy condition is examined
independently using the general power-law solutions.
The combined restrictions on the model parameters
may subsequently be investigated by intersecting
the conditions obtained for the three sources.

A conceptual qualification is necessary when applying
these energy conditions to the effective sources of
Formulation~I. In the Jordan frame, the quantities
$\rho_\phi$ and $p_\phi$ arise from a particular
rearrangement of the BD field equations
and do not necessarily describe an independently
conserved physical fluid. 
As emphasized in Ref.~\cite{torres2002quintessence}, the effective EMT associated with the scalar-field
defined in this manner does
not, in general, obey the standard perfect-fluid
conservation law, and the ratio $p_\phi/\rho_\phi$
need not coincide with the phenomenological
EoS parameter relevant to cosmological
observables. Consequently, the energy conditions
examined here should be understood as algebraic
constraints on the effective sources defined within
Formulation~I, rather than as direct observational
criteria or independent geometrical focusing
conditions. Nevertheless, their systematic analysis
provides a useful characterization of the exact
cosmological solutions and permits a consistent
comparison of the ordinary-matter, scalar-field,
and total effective contributions. The alternative
formulation, Formulation~II, is considered separately.

\subsubsection{Energy conditions for ordinary matter}
\label{EC_matter_Sub}
\vspace{4pt}

Applying the energy conditions defined above to the
ordinary matter sector yields the
constraints summarized in Table~\ref{EC_matter}.

\begin{table}[htbp]
\centering
\caption{Energy conditions for the ordinary matter
sector, derived from the general
power-law solutions without imposing prior
energy-density positivity constraints. Here,
$F=F(A,B,\omega)$.}
\label{EC_matter}
\renewcommand{\arraystretch}{1.35}
\begin{tabular}{ll}
\hline
\textbf{Energy condition} &
\textbf{Constraints} \\
\hline

NEC &
$F\geq 0$ \\

WEC &
$F\geq 0,\quad \dfrac{F}{2-B}\geq 0$ \\

DEC &
$\begin{aligned}
&F=0,\quad\text{or}
&F>0,\quad 2-4A\leq B<2
\end{aligned}$ \\

SEC &
$\begin{aligned}
&F=0,\quad\text{or}
&F>0,\quad B\leq 2-2A
\end{aligned}$ \\

\hline
\end{tabular}
\end{table}

An important distinction emerges between the NEC
and the remaining energy conditions. The NEC requires
only $F\geq 0$, without independently restricting
the exponent $B$. For a nonvanishing matter sector
($F>0$), the WEC additionally requires $B<2$,
while the DEC and SEC impose further restrictions
on the power-law exponents, as indicated in
Table~\ref{EC_matter}. The special case $F=0$ corresponds to the absence
of ordinary matter ($T_{\mu\nu}^{(\rm m)}=0$),
for which all four energy conditions are
trivially satisfied.

\subsubsection{Energy conditions for the effective BD scalar sector within Formulation~I}
\label{EC_scalar_sub}

\vspace{4pt}

Applying the energy conditions introduced above to the
effective BD scalar sector of Formulation I yields the
constraints summarized in Table~\ref{EC_scalar}.

\begin{table}[htbp]
\centering
\caption{Energy conditions for the effective BD scalar
sector in Formulation I, expressed in terms of
$F=F(A,B,\omega)$ and the power-law exponents.}
\label{EC_scalar}
\renewcommand{\arraystretch}{1.5}
\begin{tabular}{ll}
\hline
\textbf{Energy condition} &
\textbf{Constraints} \\
\hline

NEC &
$F\leq A$ \\

WEC &
$\displaystyle F\leq A,\quad
\frac{F}{2-B}\leq\frac{A}{2}$ \\

DEC &
$\displaystyle F\leq A,\quad
A(2A-1)-\frac{F(4A+B-2)}{2-B}\geq0$ \\

SEC &
$\displaystyle F\leq A,\quad
A(1-A)-\frac{F(2-B-2A)}{2-B}\geq0$ \\

\hline
\end{tabular}
\end{table}

\subsubsection{Energy conditions for the total effective source within Formulation~I}
\label{EC_total_SubSec}
\vspace{4pt}

The total effective energy density and pressure in
Formulation I are obtained by combining the ordinary-matter
and BD scalar contributions, respectively:
\begin{equation}\label{EC_rho_p_total}
\rho_{\mathrm{tot}}
=\rho_m+\rho_\phi
=\phi_0 A^2 t^{B-2},
\qquad
p_{\mathrm{tot}}
=p_m+p_\phi
=\phi_0 A(1-A)t^{B-2}.
\end{equation}
Notably, the dependence on the auxiliary function
$F(A,B,\omega)$ cancels identically in both expressions.
Applying the energy conditions defined above to this
combined effective source yields the constraints
summarized in Table~\ref{EC_total}.

\begin{table}[htbp]
\centering
\caption{Energy conditions for the total source in Formulation I, obtained from the general
power-law solutions.}
\label{EC_total}
\renewcommand{\arraystretch}{1.35}
\begin{tabular}{ll}
\hline
\textbf{Energy condition} &
\textbf{Constraints} \\
\hline

NEC & Always satisfied for $A>0$ \\

WEC & Always satisfied for $A>0$ \\

DEC & $A\geq \dfrac{1}{2}$ \\

SEC & $0<A\leq 1$ \\

\hline
\end{tabular}
\end{table}

In particular, the SEC requires $A\leq 1$,
whereas accelerated expansion occurs for $A>1$.
Thus, accelerated power-law solutions necessarily
violate the SEC of the total effective source
within Formulation I.


\subsubsection{Joint energy conditions and constraints on the
Brans--Dicke coupling parameter}
\label{EC_joint}
\vspace{4pt}

Having examined the energy conditions for ordinary matter,
the effective BD scalar sector, and the total effective
source separately, we now determine the constraints under
which each energy condition is simultaneously satisfied
by all three sectors. The resulting joint constraints,
expressed in terms of $A$, $B$, and the auxiliary function
$F(A,B,\omega)$, are summarized in
Table~\ref{EC_joint_F}.

\begin{table}[htbp]
\centering
\caption{Joint energy conditions for the ordinary-matter,
effective BD scalar, and total effective sectors.}
\label{EC_joint_F}
\renewcommand{\arraystretch}{1.8}

\begin{tabular}{@{}l|l@{}}
\hline
\textbf{Condition} &
\textbf{Joint constraints on $A,B,F$} \\
\hline

NEC &
$0\leq F\leq A$ \\
\hline

WEC &
$0\leq F\leq A,\quad
0\leq\dfrac{F}{2-B}\leq\dfrac{A}{2}$ \\
\hline

DEC &
$\begin{gathered}
A\geq\frac12,\quad 0\leq F\leq A,\quad 
0\leq\dfrac{F(4A+B-2)}{2-B}
\leq A(2A-1)
\end{gathered}$ \\
\hline

SEC &
$\begin{gathered}
0<A\leq1,\quad 0\leq F\leq A,\quad 
0\leq\dfrac{F(2-B-2A)}{2-B}
\leq A(1-A)
\end{gathered}$ \\
\hline

\end{tabular}
\end{table}

We next express the joint energy conditions
as admissible intervals for the BD coupling
parameter $\omega$.
Using the previously introduced critical
value $\omega_m$ given by  Eq.~\eqref{critical_omega}, the auxiliary function
can be written as $F=B^2(\omega_m-\omega)$.

For a compact presentation of the resulting intervals,
we retain the previously defined critical values
$\omega_m$ and $\omega_\phi$ and introduce the
following additional quantities:

\begin{align}
\omega_N &\equiv
\frac{A+1}{B}-1,
\label{EC_omega_N}\\[2mm]
\omega_D &\equiv
\omega_m-
\frac{A(2A-1)(2-B)}
{B^2(4A+B-2)},
\label{EC_omega_D}\\[2mm]
\omega_{S} &\equiv
\omega_m-
\frac{A(1-A)(2-B)}
{B^2(2-B-2A)}.
\label{EC_omega_Sminus}
\end{align}

These auxiliary boundaries are used only in the
parameter domains where their denominators are nonzero.
The resulting admissible intervals are presented
separately for $B<2$ and $B>2$, with the nonvanishing
matter branch $F>0$ distinguished from the special
case $F=0$.

\begin{table}[htbp]
\centering
\caption{Joint energy conditions for $B<2$ and $F>0$.}
\label{EC_joint_Blt2}
\renewcommand{\arraystretch}{1.6}

\begin{tabular}{@{}l|ll@{}}
\hline
\textbf{Condition} &
\textbf{Constraints on $A,B$} &
\textbf{Admissible $\omega$} \\
\hline

NEC &
$A>0,\ B<2,\ B\neq0$ &
$\omega_N\leq\omega<\omega_m$ \\
\hline

\multirow{2}{*}{WEC}
& $B<0$
& $\omega_N\leq\omega<\omega_m$ \\
\cline{2-3}
& $0<B<2$
& $\omega_\phi\leq\omega<\omega_m$ \\
\hline

\multirow{2}{*}{DEC}
& $A>\frac12,\ 2-4A\leq B<0$
& $\omega_N\leq\omega<\omega_m$ \\
\cline{2-3}
& $A>\frac12,\ 0<B<2$
& $\omega_D\leq\omega<\omega_m$ \\
\hline

\multirow{2}{*}{SEC}
& $0<A<1,\ B<0$
& $\omega_{S}\leq\omega<\omega_m$ \\
\cline{2-3}
& $0<A<1,\ 0<B\leq2-2A$
& $\omega_N\leq\omega<\omega_m$ \\
\hline

\end{tabular}
\end{table}

\begin{table}[htbp]
\centering
\caption{Joint energy conditions for $B>2$ and $F>0$.}
\label{EC_joint_Bgt2}
\renewcommand{\arraystretch}{1.7}

\begin{tabular}{@{}l|ll@{}}
\hline
\textbf{Condition} &
\textbf{Constraints on $A,B$} &
\textbf{Admissible $\omega$} \\
\hline

NEC &
$A>0,\ B>2$ &
$\omega_N\leq\omega<\omega_m$ \\
\hline

WEC &
No admissible solutions &
$\varnothing$ \\
\hline

DEC &
No admissible solutions &
$\varnothing$ \\
\hline

SEC &
$0<A<1,\ B>2$ &
$\omega_{S}\leq\omega<\omega_m$ \\
\hline

\end{tabular}
\end{table}

Finally, we consider the special case $F=0$,
corresponding to $\omega=\omega_m$. In this branch,
the ordinary-matter energy density and pressure vanish,
$\rho_m=p_m=0$, while the effective BD scalar sector
may remain nonzero. The joint energy conditions then
reduce to the constraints summarized in
Table~\ref{EC_joint_Fzero}.

\begin{table}[htbp]
\centering
\caption{Joint energy conditions in the special branch
$F=0$.}
\label{EC_joint_Fzero}
\renewcommand{\arraystretch}{1.6}

\begin{tabular}{@{}l|lll@{}}
\hline
\textbf{Condition} &
\textbf{Constraint on $A$} &
\textbf{Constraint on $B$} &
\textbf{Admissible $\omega$} \\
\hline

NEC &
$A>0$ &
$B\neq0,2$ &
$\omega=\omega_m$ \\
\hline

WEC &
$A>0$ &
$B\neq0,2$ &
$\omega=\omega_m$ \\
\hline

DEC &
$A\geq\frac12$ &
$B\neq0,2$ &
$\omega=\omega_m$ \\
\hline

SEC &
$0<A\leq1$ &
$B\neq0,2$ &
$\omega=\omega_m$ \\
\hline

\end{tabular}
\end{table}

In all the above tables, the excluded coupling value
$\omega=-2$ is understood to be omitted, consistently
with the assumptions of the general power-law branch.

We emphasize that satisfaction of the effective
energy conditions does not necessarily imply
the positivity of the fundamental scalar kinetic
coefficient or perturbative stability.


\section{Einstein-like reformulation and effective cosmological variables: Formulation~II}
\label{Formulation_II}

\vspace{4pt}

The effective energy density and pressure associated
with the BD scalar field in the preceding formulation
provide a useful characterization of its contribution
to the cosmological dynamics. However, owing to the
nonminimal coupling between the scalar field and
gravity, the corresponding effective EMT is not, in general, separately conserved.
Consequently, the ratio of these quantities need not
coincide with the EoS parameter of an independently
conserved cosmological component.

An alternative approach consists in recasting the
gravitational field equations into an Einstein-like
form with a constant gravitational coupling, while
absorbing the remaining nonminimal-coupling
contributions into a redefined effective
energy--momentum tensor. This formulation has been
employed by Torres \cite{torres2002quintessence}
in the study of quintessence in scalar--tensor gravity
and discussed explicitly in the context of BD theory
by Faraoni \cite{Faraoni2004}. The latter also
highlighted its structural analogy with the improved
EMT introduced in Ref.~\cite{callan1970new}.

Following this approach, we formulate the corresponding
Einstein-like description of BD gravity in $(2+1)$
dimensions, remaining entirely within the Jordan frame.
Our aim is to investigate the effective cosmological
variables associated with the resulting conserved
scalar sector for the exact power-law solutions
and to compare their physical interpretation with
that obtained in Formulation~I.

The three-dimensional field equations~\eqref{BD_field_equations} can be rearranged into
the Einstein-like form
\begin{equation}
G_{\mu\nu}
=
T_{\mu\nu}^{(m)}
+\widetilde T_{\mu\nu}^{(\phi)},
\end{equation}
where the new effective EMT associated with the scalar field is
\begin{equation}
\begin{aligned}
\widetilde T_{\mu\nu}^{(\phi)}
\equiv{}&
\frac{\omega}{\phi^2}
\left[
\nabla_\mu\phi\nabla_\nu\phi
-\frac12g_{\mu\nu}(\nabla\phi)^2
\right]
+\frac1\phi
\left[
\nabla_\mu\nabla_\nu\phi
-g_{\mu\nu}\Box\phi
\right]
\\
&-\frac{V(\phi)}{2\phi}g_{\mu\nu}
+\left(\frac1\phi-1\right)
T_{\mu\nu}^{(m)}.
\end{aligned}
\label{effective_scalar_tensor}
\end{equation}

Using the definition of $T_{\mu\nu}^{(\phi)}$
in Eq. \eqref{BD_scalar_EMT}, a relation between the effective EMTs of two viewpoints is given by
$\widetilde{T}_{\mu\nu}^{(\phi)}
= T_{\mu\nu}^{(\phi)}/\phi
+ (\phi^{-1}-1)T_{\mu\nu}^{(m)}$.
The additional matter contribution reflects the
nonminimal coupling of the BD scalar field to gravity.
Consequently, the redefined EMT represents an effective
gravitational source rather than a tensor constructed
exclusively from the scalar field.

For the spatially flat $(2+1)$-dimensional
FLRW geometry, the redefined effective EMT
takes the perfect-fluid form, with the
corresponding energy density and pressure
given by
\begin{equation}\label{tilda_rho_phi}
\widetilde\rho_\phi
=
\frac{\omega\dot\phi^2}{2\phi^2}
-\frac{2H\dot\phi}{\phi}
+\frac{V(\phi)}{2\phi}
+\left(\frac1\phi-1\right)\rho_{\rm m},
\end{equation}
and
\begin{equation}\label{tilda_p_phi}
\begin{aligned}
\widetilde p_\phi
={}&
\frac{\omega\dot\phi^2}{2\phi^2}
+\frac{\ddot\phi+H\dot\phi}{\phi}
-\frac{V(\phi)}{2\phi}
+\left(\frac1\phi-1\right)p_{\rm m}.
\end{aligned}
\end{equation}

Assuming separate conservation of ordinary
matter, the contracted Bianchi identity
implies
$\nabla^\mu\widetilde{T}_{\mu\nu}^{(\phi)}=0$,
which, for the FLRW geometry, reduces to
\begin{equation}\label{tilde_scalar_conservation}
\dot{\widetilde{\rho}}_\phi
+2H\left(\widetilde{\rho}_\phi
+\widetilde{p}_\phi\right)=0.
\end{equation}

The cosmological field equations~\eqref{3D_Friedmann} and~\eqref{3D_acceleration} can thus
be expressed in the Einstein-like form
\begin{equation}
H^2=\rho_{\rm m}+\widetilde{\rho}_\phi,
\label{einstein_like_friedmann_1}
\end{equation}
\begin{equation}
\dot H+H^2
=-\left(p_{\rm m}+\widetilde p_\phi\right),
\label{einstein_like_friedmann_2}
\end{equation}
where the density and
pressure in the two formulations are
related by
\begin{equation}\label{tilde_scalar_density}
\widetilde{\rho}_\phi
=
\frac{\rho_\phi}{\phi}
+\left(\frac{1}{\phi}-1\right)\rho_{\rm m}
\end{equation}
and
\begin{equation}\label{tilde_scalar_pressure}
\widetilde p_\phi
=
\frac{p_\phi}{\phi}
+\left(\frac{1}{\phi}-1\right)p_{\rm m}.
\end{equation}

By substituting the energy densities and
pressures obtained in Formulation I into
the above relations, the energy density and pressure 
associated with the scalar-field in Formulation II
can be expressed explicitly in terms of
our exact power-law solutions.

The additional terms account for the
time-dependent gravitational coupling
associated with the BD field.
They arise from an algebraic rearrangement
of the original equations and introduce
no additional degrees of freedom.
Importantly, this Einstein-like formulation
remains entirely within the Jordan frame
and should not be confused with a conformal
transformation to the Einstein frame.


In Formulation II, the effective critical
density is defined as
$\widetilde{\rho}_{\rm crit}=H^2$.
The corresponding density parameters are
\begin{equation}\label{tilde_density_parameters}
\widetilde{\Omega}_{\rm m}
=
\frac{\rho_{\rm m}}{H^2},
\qquad
\widetilde{\Omega}_\phi
=
\frac{\widetilde{\rho}_\phi}{H^2},
\end{equation}
which satisfy
$\widetilde{\Omega}_m+
\widetilde{\Omega}_\phi=1$.
Their relations to the density parameters
in Formulation I are
\begin{equation}\label{omega_representation_relation}
\widetilde{\Omega}_{\rm m}
=
\phi\,\Omega_{\rm m},
\qquad
\widetilde{\Omega}_\phi
=\Omega_\phi+(1-\phi)\Omega_{\rm m}
=1-\phi\Omega_{\rm m}.
\end{equation}

Thus, the two formulations describe the
same cosmological background but assign
different effective density fractions
to its constituent sectors.

We define the effective scalar-field EoS parameter as
$\widetilde{W}_{\phi}\equiv
\widetilde{p}_{\phi}/\widetilde{\rho}_{\phi}$,
provided that $\widetilde{\rho}_{\phi}\neq 0$,
and the total effective EoS parameter as
$\widetilde{W}_{\rm eff}\equiv
\widetilde{p}_{\rm tot}/\widetilde{\rho}_{\rm tot}$,
where $\widetilde{p}_{\rm tot}=p_m+\widetilde{p}_{\phi}$
and $\widetilde{\rho}_{\rm tot}=\rho_m+\widetilde{\rho}_{\phi}$.
Whenever the relevant EoS parameters are well defined,
these definitions yield
$\widetilde{W}_{\rm eff}=W_m\widetilde{\Omega}_m
+\widetilde{W}_{\phi}\widetilde{\Omega}_{\phi}$.

Unlike the effective scalar sector in
Formulation I, the redefined scalar sector
obeys a standard continuity equation.
This property provides a dynamical basis
for interpreting $\widetilde{W}_\phi$
as the EoS parameter of a separately
conserved effective cosmological component.

The resulting formulation offers a consistent
basis for examining the expansion history,
effective energy conditions, and possible
phantom-like behavior of the exact
cosmological solutions.

\subsection{Analysis of exact power-law solutions within Formulation~II}
\label{einstein_like_power_law}
\vspace{4pt}

We now apply the Einstein-like formulation to
the exact power-law solutions obtained earlier.
Our aim is to examine how the same cosmological
background is characterized by the original
BD variables and their conserved
effective counterparts. In particular, the
geometrical evolution is unchanged by the
reformulation, whereas the effective density
fractions and scalar-field EoS
may acquire a different time dependence.


Since the total energy density and pressure
are rescaled by the same factor, the total effective EoS parameter is invariant
under the change between the two formulations,
irrespective of the number of spacetime dimensions.
In particular, for our three-dimensional
power-law solutions, we obtain
\begin{equation}\label{q_total_eos_relation}
W_{\rm eff}=\widetilde{W}_{\rm eff}
=q=\frac{1}{A}-1.
\end{equation}

Using the relations between the density parameters
in Eq.~\eqref{omega_representation_relation}, together with
$\Omega_m+\Omega_\phi=1$, we obtain
\begin{equation}\label{original_tilde_eos_relation}
\widetilde W_\phi=
\frac{
W_\phi\Omega_\phi+
(1-\phi)W_{\rm m}\Omega_{\rm m}
}{
\Omega_\phi+(1-\phi)\Omega_{\rm m}
}.
\end{equation}
The relation~\eqref{original_tilde_eos_relation} holds whenever the relevant
EoS parameters are well defined and
reflects the different decompositions
of the same gravitational dynamics.


For the exact power-law solutions, the
density parameters in Formulation I
remain constant, whereas their counterparts
in Formulation II evolve according to
\begin{equation}\label{power_law_tilde_omegas}
\widetilde{\Omega}_m(t)
=\frac{\phi_0 M}{A^2}t^B,
\qquad
\widetilde{\Omega}_\phi(t)
=1-\frac{\phi_0 M}{A^2}t^B.
\end{equation}

Using the relation
$B=2-2A(1+W_m)$, the effective scalar-field
EoS parameter in Formulation II can be
expressed as
\begin{equation}\label{tilde_W_q_B}
\widetilde{W}_\phi
=\frac{q-W_m\widetilde{\Omega}_m}
{1-\widetilde{\Omega}_m}
=q+\frac{B}{2A}\left(
\frac{\widetilde{\Omega}_m}
{1-\widetilde{\Omega}_m}\right),
\end{equation}
where $\widetilde{\Omega}_m\neq1$.
This expression directly connects $\widetilde{W}_\phi$
with the geometrical deceleration parameter
and the evolving matter density fraction.

For $\phi_0>0$, $A>0$, and $t>0$, the positivity
of the energy density associated with ordinary matter requires $M>0$.
According to Eq.~\eqref{power_law_tilde_omegas}, the simultaneous positivity
of the energy densities associated with the ordinary matter and scalar field requires
$0<\widetilde{\Omega}_{\rm m}<1$.
Within this positive-density domain, the phantom
condition $\widetilde{W}_\phi<-1$ is equivalent to
\begin{equation}\label{tilde_phantom_condition}
(1+W_{\rm m})\widetilde\Omega_{\rm m}>\frac1A.
\end{equation}

For ordinary matter with $W_{\rm m}>-1$, a
positive-density phantom regime can exist only
if $A(1+W_{\rm m})>1$, or equivalently, $B<0$.
Using Eqs.~~\eqref{reconstructed_indices}, ~\eqref{power_law_tilde_omegas}, and~\eqref{tilde_phantom_condition}, the phantom-divide
crossing, characterized by $\widetilde{W}_\phi(t_c)=-1$,
occurs at
\begin{equation}\label{Omega_Tau_c}
\begin{aligned}
\widetilde{\Omega}_m(t_c)
&=\frac{1}{A(1+W_m)}
=\frac{2}{2-B},\\
t_c^B
&=\frac{2A^2}{(2-B)\phi_0 M}.
\end{aligned}
\end{equation}


Differentiating Eq.~\eqref{tilde_W_q_B} with respect to cosmic
time and using Eq.~\eqref{power_law_tilde_omegas}, we obtain
\begin{equation}
\frac{d\widetilde W_\phi}{dt}
=
\frac{B^2}{2At}
\frac{\widetilde\Omega_{\rm m}}
{(1-\widetilde\Omega_{\rm m})^2}.
\label{tilde_W_time_derivative}
\end{equation}
For expanding solutions with positive matter density,
this derivative is strictly positive whenever
$B\neq0$ and $\widetilde{\Omega}_\phi\neq0$.
Consequently, a positive-density phantom-divide
crossing can occur only from $\widetilde{W}_\phi<-1$
to $\widetilde{W}_\phi>-1$.
However, superacceleration is excluded, since
$\widetilde{W}_{\rm eff}=q=A^{-1}-1>-1$
and $\dot{H}=-A/t^2<0$ throughout the expanding
power-law family.

\subsubsection{Combined admissibility conditions and phantom-divide crossing}

\label{physical_admissibility}
\vspace{4pt}

As is evident from Eqs.~\eqref{tilde_scalar_density} and~\eqref{tilde_scalar_pressure},
the redefined energy density
and pressure in Formulation~II involve
contributions from both the ordinary-matter
and scalar sectors of Formulation~I.
This motivates us to investigate whether
solutions satisfying the positivity conditions
in Formulation~I can exhibit phantom-divide
crossing within Formulation~II while maintaining $\widetilde{\rho}_\phi(t_c)>0$.

To this end, we adopt a combined set of
positivity requirements associated with the
two formulations. The positivity of $\rho_\phi$
is therefore imposed as an additional selection
criterion for the comparative analysis, rather
than as a necessary condition for the
admissibility of Formulation~II itself.

For the regular power-law family, the matter
amplitude is determined by~\eqref{matter_amplitude},
where $M=\rho_0/\phi_0$. As established
previously for the Formulation~I, simultaneous positivity of the densities associated with the 
ordinary-matter and scalar-field requires~$0<M<A^2$.
In the branch $B<0$, which is relevant for
positive-density phantom behavior of the
redefined scalar sector, these inequalities
restrict the BD parameter to $\omega_\phi<\omega<\omega_{\rm m}$, 
where $\omega_{\rm m}$ and $\omega_\phi$ were given by~\eqref{critical_omega}.

A further distinction concerns the effective EoS parameter associated with the phantom and the sign of the
scalar kinetic term. For the present action,
assuming $\phi>0$, a positive scalar kinetic
coefficient after conformal transformation
requires $\omega>-2$ in $(2+1)$ dimensions.
This condition is not equivalent to
$\widetilde W_\phi\geq-1$, since the latter
characterizes an effective fluid defined
through the Einstein-like rearrangement,
rather than the kinetic structure of the
fundamental scalar degree of freedom.
Combining these requirements, the admissible
coupling interval becomes
\begin{equation}\label{admissibility_combined_omega}
\max\{-2,\omega_\phi\}<\omega<\omega_{\rm m}.
\end{equation}
For $B<0$, one has $\omega_\phi<\omega_{\rm m}$,
so this interval is nonempty precisely when
$\omega_{\rm m}>-2$. Using~\eqref{critical_omega}, we obtain $\omega_{\rm m}+2
={(B+1)(B+A)}/{B^2},$
which yields a compact criterion
\begin{equation}\label{admissibility_AB_condition}
(B+1)(B+A)>0.
\end{equation}

The positivity condition in the Einstein-like
decomposition imposes an additional restriction
on the time domain. For $B<0$ and $\rho_0>0$,
the matter density fraction
$\widetilde\Omega_{\rm m}=\rho_0t^B/A^2$
decreases monotonically. 

Let $t_\ast$ denote the cosmic time at which
$\widetilde{\rho}_\phi(t_\ast)=0$, or equivalently,
$\widetilde{\Omega}_{\rm m}(t_\ast)=1$,
yielding $t_\ast^B=A^2/\rho_0$.
The phantom-divide crossing occurs at $t_c$,
where $\widetilde\Omega_{\rm m}(t_c)
={2}/{(2-B)}.$ Since $B<0$ implies
$0<2/(2-B)<1$, monotonicity gives $t_*<t_c$.
Consequently, $\widetilde{\rho}_\phi>0$ for
$t>t_\ast$, and $\widetilde{W}_\phi$ evolves
through the sequence
\begin{equation}
\begin{aligned}
t_*<t<t_c &: \quad
\widetilde W_\phi<-1,\\
t=t_c &: \quad
\widetilde W_\phi=-1,\\
t>t_c &: \quad
\widetilde W_\phi>-1.
\end{aligned}
\label{admissibility_phantom_sequence}
\end{equation}
At $t=t_*$, the ratio
$\widetilde p_\phi/\widetilde\rho_\phi$
is undefined, whereas the Einstein-like
Friedmann equations themselves remain
regular. The crossing at $t_c$ is therefore
distinct from the zero-density boundary.

These results show that a regular expanding
power-law solution with $B<0$ and positive
matter amplitude admits a positive-density
effective phantom interval followed by a
nonphantom interval, provided that the
solution is considered over a time domain
containing both regimes. Throughout this
evolution, the background deceleration
parameter remains constant,
$q=1/A-1>-1$, and no superaccelerated
expansion occurs.

To examine the dependence of phantom-divide
crossing on the EoS parameter associated with the ordinary matter, we consider
dust, radiation in two spatial dimensions, and
a representative negative-pressure fluid with
$W_m=-1/2$. Substituting the scaling relation
$B=2-2A(1+W_m)$ obtained from~\eqref{reconstructed_indices} into the conditions $B<0$ and~\eqref{admissibility_AB_condition}, we obtain the allowed ranges of $A$
summarized in Table~\ref{admissibility_matter}.

\begin{table}[htbp]
\centering
\caption{Parameter ranges admitting a
positive-density effective phantom-divide
crossing, together with a nonempty coupling
interval satisfying $\omega>-2$.
All solutions have $A>0$, $\phi_0>0$,
and $0<M<A^2$. The listed ranges specify
the existence of an admissible coupling,
not every possible value of $\omega$.}
\label{admissibility_matter}
\small
\begin{tabular}{llll}
\hline
Ordinary matter & $W_{\rm m}$ &
Allowed $A$ & Expansion \\
\hline
Dust
& $0$
& $1<A<3/2$
& Accelerated \\

Dust
& $0$
& $A>2$
& Accelerated \\

Radiation
& $1/2$
& $2/3<A<1$
& Decelerated \\

Radiation
& $1/2$
& $A>1$
& Accelerated \\

Negative-pressure fluid
& $-1/2$
& $2<A<3$
& Accelerated \\
\hline
\end{tabular}
\end{table}

In all the parameter ranges listed in
Table~\ref{admissibility_matter}, the BD field
decreases with cosmic time because $B<0$.
Nevertheless, whether the expansion is accelerated
or decelerated is determined by $A$.
In particular, for radiation ($W_{\rm m}=1/2$),
solutions with $2/3<A<1$ exhibit phantom-divide
crossing of $\widetilde{W}_\phi$ while the
universe remains decelerating.

This behavior illustrates the distinction between
$\widetilde{W}_\phi$ and the geometrical deceleration
parameter $q$. Although $\widetilde{W}_\phi<-1$
can occur for $\omega>-2$, the total effective EoS
remains $\widetilde{W}_{\rm eff}=q>-1$.
Thus, effective phantom behavior does not
by itself imply either a ghost degree of
freedom or superacceleration of the
cosmological background.

\subsubsection{Cosmological classification for
different matter sources}
\label{matter_classification}
\vspace{4pt}

We next examine how different ordinary-matter sources
influence cosmic expansion and compare the corresponding
density parameters and EoS parameters associated with the scalar-field,
$W_\phi$ and $\widetilde{W}_\phi$, in Formulations~I
and~II, respectively.

For the power-law solutions, using Eqs.~\eqref{reconstructed_indices}, \eqref{3D_density_sum} and \eqref{Weff-q}, the EoS
parameter associated with the scalar field in Formulation~I can be expressed as
\begin{equation}\label{classification_original_W}
W_\phi
=
\frac{q-W_{\rm m}\Omega_{\rm m}}{1-\Omega_{\rm m}}
=
q+\frac{B}{2A}
\frac{\Omega_{\rm m}}{\Omega_\phi},
\end{equation}
where $\Omega_{\rm m}=M/A^2$ and
$\Omega_\phi=1-\Omega_{\rm m}$ are constant.
By contrast, in Formulation~II,
$\widetilde{W}_\phi$ is given by Eq.~\eqref{tilde_W_q_B},
with the time-dependent density parameters
specified in Eq.~\eqref{power_law_tilde_omegas}.
Consequently, $W_\phi$ remains constant,
whereas $\widetilde{W}_\phi$ generally evolves
with cosmic time.

In Formulation~I, using Eq.~\eqref{classification_original_W} and assuming
$0<\Omega_{\rm m}<1$ and $W_{\rm m}>-1$,
the phantom condition $W_\phi<-1$
is equivalent to
\begin{equation}
\Omega_{\rm m}>
\frac{1}{A(1+W_{\rm m})}.
\label{classification_original_phantom}
\end{equation}
In Formulation~II, the corresponding condition
for $\widetilde{W}_\phi<-1$ has already been
established in Eq.~\eqref{tilde_phantom_condition}.
Thus, the two phantom criteria have the
same algebraic structure but involve different
matter density parameters. While the former remains
time-independent, the latter may evolve during
cosmic expansion.

We now apply these general results to three
representative ordinary matter sources: dust, radiation,
and a negative-pressure fluid.

\paragraph{\textbf{Pressureless matter:}}

For dust ($W_m=0$), the scaling relation reduces to
$B=2(1-A)$. Using $q=A^{-1}-1$, the two scalar
EoS parameters reduce to
$W_\phi=q/(1-\Omega_m)$ and
$\widetilde{W}_\phi=q/(1-\widetilde{\Omega}_m)$.

For $A>1$, the universe accelerates and the BD
field decreases with cosmic time.
In Formulation~II, assuming $\rho_{\rm m}>0$
and $\widetilde{\rho}_\phi>0$, the phantom
condition $\widetilde{W}_\phi<-1$ requires
$1/A<\widetilde{\Omega}_{\rm m}<1$.
A nonempty interval of $\omega$ satisfying
$0<M<A^2$ and $\omega>-2$ exists for
$1<A<3/2$ or $A>2$.


\paragraph{\textbf{Radiation:}}

For radiation in three spacetime dimensions, using 
$W_{\rm m}=1/2$, the scaling relation~\eqref{reconstructed_indices} reduces 
to $B=2-3A$. The corresponding scalar-field
EoS parameters in Formulations~I and~II are
$W_\phi=(q-\Omega_{\rm m}/2)/(1-\Omega_{\rm m})$
and
$\widetilde{W}_\phi=(q-\widetilde{\Omega}_{\rm m}/2)/
(1-\widetilde{\Omega}_{\rm m})$, respectively.

In Formulation~II, assuming $\rho_{\rm m}>0$
and $\widetilde{\rho}_\phi>0$, Eq.~\eqref{tilde_phantom_condition} implies
that the phantom condition $\widetilde{W}_\phi<-1$
requires $2/(3A)<\widetilde{\Omega}_{\rm m}<1$,
which is possible only for $A>2/3$.
For $2/3<A<1$, this behavior occurs during
decelerated expansion ($q>0$), whereas for
$A>1$ it occurs during accelerated expansion ($q<0$).
According to Eqs.~\eqref{admissibility_combined_omega} and~\eqref{admissibility_AB_condition}, a nonempty interval
of $\omega$ satisfying $0<M<A^2$ and $\omega>-2$
exists in both ranges, with $A=1$ excluded.

\paragraph{\textbf{Negative-pressure matter:}}
As a representative negative-pressure source, we
consider $W_m=-1/2$, for which the scaling relation
reduces to $B=2-A$. Using $q=A^{-1}-1$, the two
scalar EoS parameters become
$W_\phi=(q+\Omega_m/2)/(1-\Omega_m)$ and
$\widetilde{W}_\phi=(q+\widetilde{\Omega}_m/2)/
(1-\widetilde{\Omega}_m)$.

In Formulation~II, assuming $\rho_{\rm m}>0$
and $\widetilde{\rho}_\phi>0$, Eq.~\eqref{tilde_phantom_condition} implies
that the phantom condition $\widetilde{W}_\phi<-1$
requires $2/A<\widetilde{\Omega}_{\rm m}<1$,
which is possible only for $A>2$. 

For this particular choice of $W_{\rm m}=-1/2$,
Eqs.~\eqref{admissibility_combined_omega} and~\eqref{admissibility_AB_condition}  imply that a nonempty interval
of $\omega$ satisfying $0<M<A^2$ and $\omega>-2$
exists only for $2<A<3$.
Throughout this interval, the universe accelerates
($q<0$) and the BD field decreases monotonically
($B<0$).

The principal results are collected in
Table~\ref{matter_dynamical_classification}.

\begin{table*}[htbp]
\centering
\caption{Classification of expanding power-law solutions
admitting phantom-divide crossing of $\widetilde{W}_\phi$
with $\widetilde{\rho}_\phi(t_c)>0$, $\omega>-2$,
and $0<M<A^2$.
Here, $\widetilde{\Omega}_{\rm m}(t_c)
=1/[A(1+W_{\rm m})]$.
}
\label{matter_dynamical_classification}
\small
\begin{tabular}{llllll}
\hline
Ordinary matter &
Allowed $A$ &
$B$ &
$q$ &
Expansion &
$\widetilde{\Omega}_{\rm m}(t_c)$ \\
\hline
Dust &
$1<A<3/2$ &
$2-2A<0$ &
$-1<q<0$ &
Accelerated &
$1/A$ \\

Dust &
$A>2$ &
$2-2A<0$ &
$-1<q<0$ &
Accelerated &
$1/A$ \\

Radiation &
$2/3<A<1$ &
$2-3A<0$ &
$q>0$ &
Decelerated &
$2/(3A)$ \\

Radiation &
$A>1$ &
$2-3A<0$ &
$-1<q<0$ &
Accelerated &
$2/(3A)$ \\

Negative pressure ($W_{\rm m}=-1/2$) &
$2<A<3$ &
$2-A<0$ &
$-1<q<0$ &
Accelerated &
$2/A$ \\
\hline
\end{tabular}
\end{table*}

For all solutions listed in
Table~\ref{matter_dynamical_classification},
both $\phi(t)$ and, according to Eq.~\eqref{power_law_tilde_omegas},
$\widetilde{\Omega}_{\rm m}(t)$ decrease
monotonically because $B<0$.
In Formulation~II, within the domain satisfying
$\rho_{\rm m}>0$ and $\widetilde{\rho}_\phi>0$,
$\widetilde{W}_\phi$ crosses the phantom divide
from below.
Remarkably, for radiation with $2/3<A<1$,
this crossing occurs during decelerated expansion ($q>0$).
Thus, $\widetilde{W}_\phi<-1$ is not a sufficient
condition for accelerated expansion.
Moreover, for the same cosmological solution,
$W_\phi$ and $\widetilde{W}_\phi$ may lie on
opposite sides of the phantom divide, despite
the identical background evolution.

\paragraph{\textbf{Illustrative solutions and effective
equation-of-state evolution:}}

To illustrate the differences between $W_\phi$ and
$\widetilde{W}_\phi$ in Formulations~I and~II,
respectively, we select three representative
solutions satisfying $A>0$, $B<0$, $0<M<A^2$,
and $\omega>-2$. The corresponding parameters
are listed in Table~\ref{illustrative_solutions}. 

\begin{table}[htbp]
\centering
\caption{Representative exact power-law solutions
with $\omega=-1$ for comparing $W_\phi$ and
$\widetilde{W}_\phi$ in Formulations~I and~II.
All solutions satisfy $A>0$, $B<0$, and $0<M<A^2$.}
\label{illustrative_solutions}

\begin{tabular}{lccc}
\hline
Parameter & Dust & Radiation & Negative pressure \\
\hline
\multicolumn{4}{l}{\textit{Selected parameters}} \\
$W_{\rm m}$ & $0$ & $1/2$ & $-1/2$ \\
$A$         & 1.25 & 0.80 & 2.50 \\
$\omega$    & $-1$ & $-1$ & $-1$ \\
\hline
\multicolumn{4}{l}{\textit{Derived quantities}} \\
$B$              & $-0.50$ & $-0.40$ & $-0.50$ \\
$M$              & 0.12500 & 0.05333 & 1.50000 \\
$\Omega_{\rm m}$ & 0.0800  & 0.0833  & 0.2400 \\
$W_\phi$         & $-0.2174$ & 0.2273 & $-0.6316$ \\
$q$              & $-0.20$ & 0.25 & $-0.60$ \\
Expansion        & Accelerated & Decelerated
                  & Accelerated \\
$\tau_c$         & 1.5625 & 1.5774 & 1.5625 \\
\hline
\end{tabular}
\end{table}

To compare the solutions independently of the
normalization of cosmic time, we introduce the
dimensionless time variable $\tau\equiv{t}/{t_\ast}$.
Using Eq.~\eqref{power_law_tilde_omegas} and $\widetilde{\Omega}_{\rm m}(t_\ast)=1$,
we obtain
\begin{equation}\label{illustrative_tau}
\widetilde{\Omega}_{\rm m}
=\left(\frac{t}{t_\ast}\right)^B
=\tau^B.
\end{equation}
For $B<0$, the condition $\widetilde{\rho}_\phi>0$
is equivalent to $\tau>1$. 
Substituting Eq.~\eqref{illustrative_tau} into Eq.~\eqref{tilde_W_q_B}, we obtain
the scalar-field EoS parameter in Formulation~II
as
\begin{equation}\label{illustrative_W_tau}
\widetilde W_\phi(\tau)
=
\frac{q-W_{\rm m}\tau^B}{1-\tau^B}.
\end{equation}
Using Eqs.~\eqref{Omega_Tau_c} and~\eqref{illustrative_tau}, the phantom-divide
crossing of $\widetilde{W}_\phi$ occurs at
$\tau_c=[2/(2-B)]^{1/B}$.
The corresponding values of $\tau_c$ for the
three representative solutions are listed
in  Table~\ref{illustrative_solutions}. 
To determine the quantities listed in
Table~\ref{illustrative_solutions},
we select three independent parameters,
$W_{\rm m}$, $A$, and $\omega$, fixing
$\omega=-1$ for all three cases.
The remaining quantities are calculated
using the analytical relations derived above.

In all three representative solutions, $W_\phi>-1$,
whereas $\widetilde{W}_\phi$ crosses the phantom
divide from below. In particular, the radiation
example with $q=0.25$ explicitly illustrates
that this crossing can occur during decelerated
expansion.

In interpreting these results, it is important to
distinguish the physical crossing time $t_c$ from
its dimensionless counterpart $\tau_c=t_c/t_\ast$.
While $t_c$ depends on the normalization of the
solution through the matter amplitude
$\rho_0=\phi_0 M$, $\tau_c$ depends exclusively
on the scalar-field exponent $B$.
Thus, within Formulation II, $\tau_c$ provides a
normalization-independent characterization of
the phantom-divide crossing of $\widetilde{W}_\phi$.
Determining $t_c$ in physical units, however,
requires fixing the solution normalization and
the reference gravitational coupling.

\begin{figure}[p]
\centering

\includegraphics[width=0.60\textwidth]{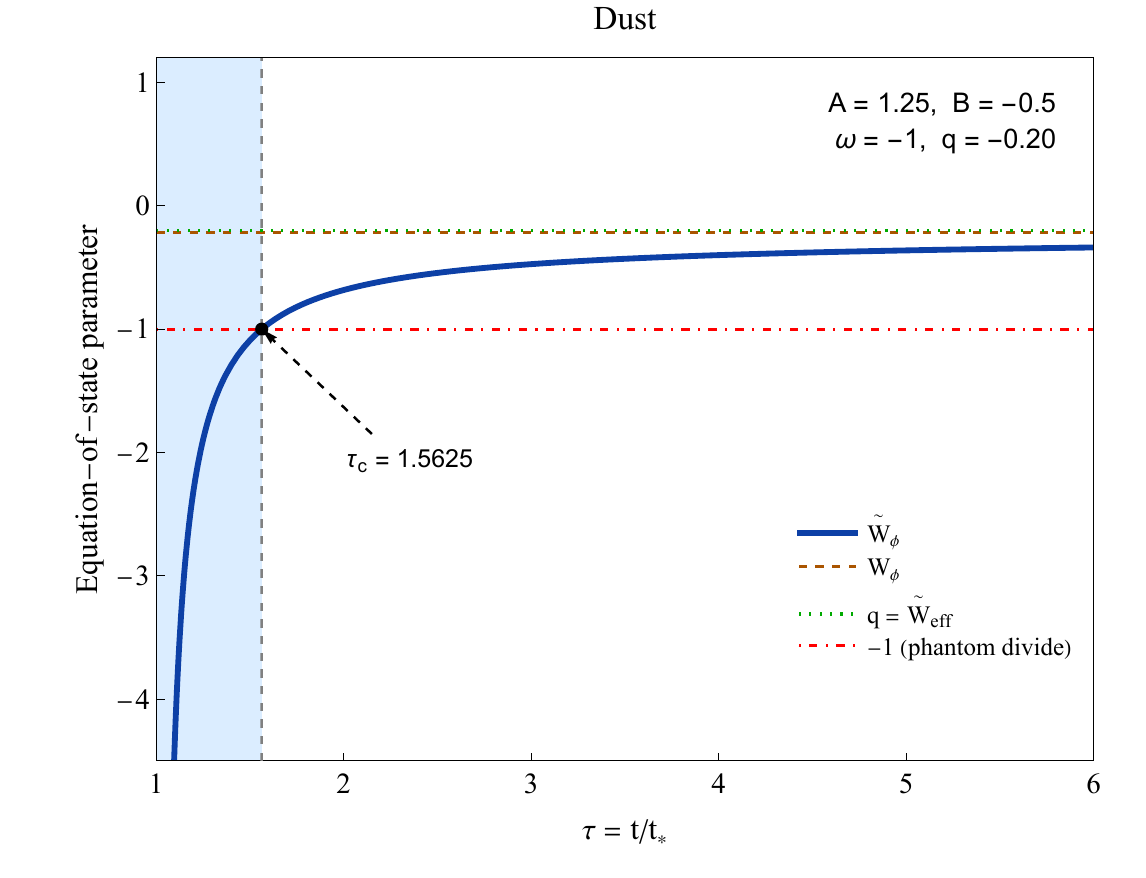}

\vspace{2mm}

\includegraphics[width=0.60\textwidth]{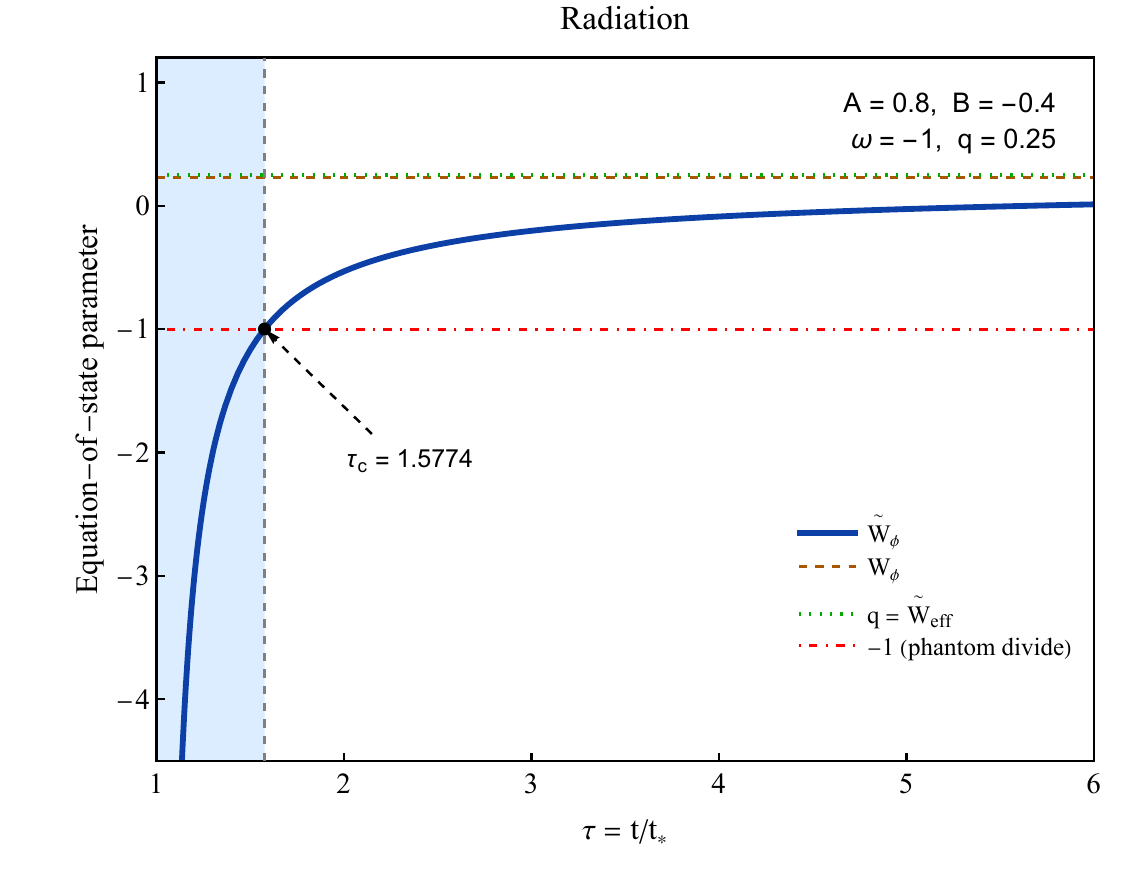}

\vspace{2mm}

\includegraphics[width=0.60\textwidth]{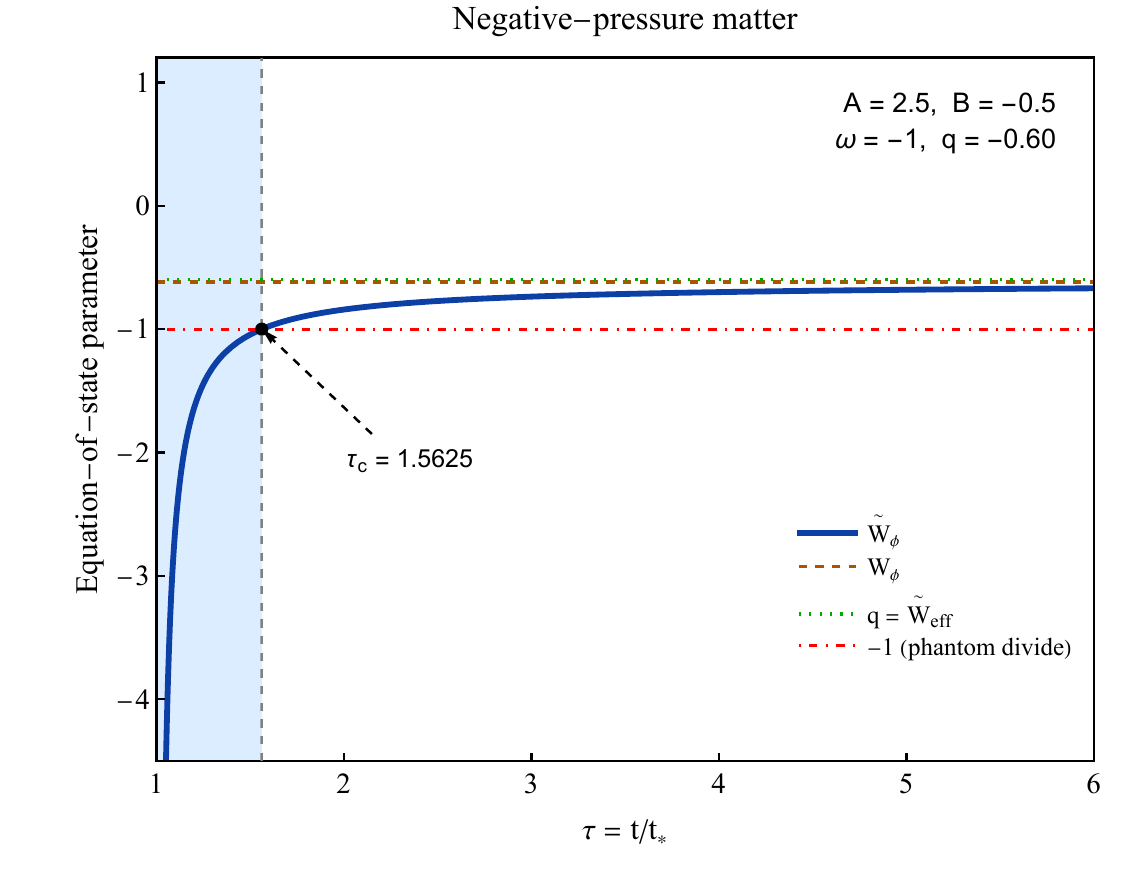}

\caption{Comparison of $W_\phi$ and
$\widetilde{W}_\phi(\tau)$ for the representative
solutions in Table~\ref{illustrative_solutions}.}
\label{bd_eos_evolution}
\end{figure}

\paragraph{\textbf{Graphical comparison of the scalar equations of state:}}
Figure~\ref{bd_eos_evolution} compares $W_\phi$
and $\widetilde{W}_\phi$ for the three representative
solutions listed in Table~\ref{illustrative_solutions}.
The solid blue curves represent
$\widetilde{W}_\phi(\tau)$ obtained from Eq.~\eqref{illustrative_W_tau},
while the dashed orange and dotted green lines
represent $W_\phi$ and $q=\widetilde{W}_{\rm eff}$,
respectively.
The dash-dotted red lines mark the phantom divide
$\widetilde{W}_\phi=-1$, and the vertical dashed
lines indicate $\tau_c$.
The light-blue regions correspond to $1<\tau<\tau_c$,
where $\widetilde{\rho}_\phi>0$ and
$\widetilde{W}_\phi<-1$.
At $\tau=1$, $\widetilde{\rho}_\phi=0$ and
$\widetilde{W}_\phi$ is undefined.

\begin{figure}[p]
\centering

\includegraphics[width=0.60\textwidth]{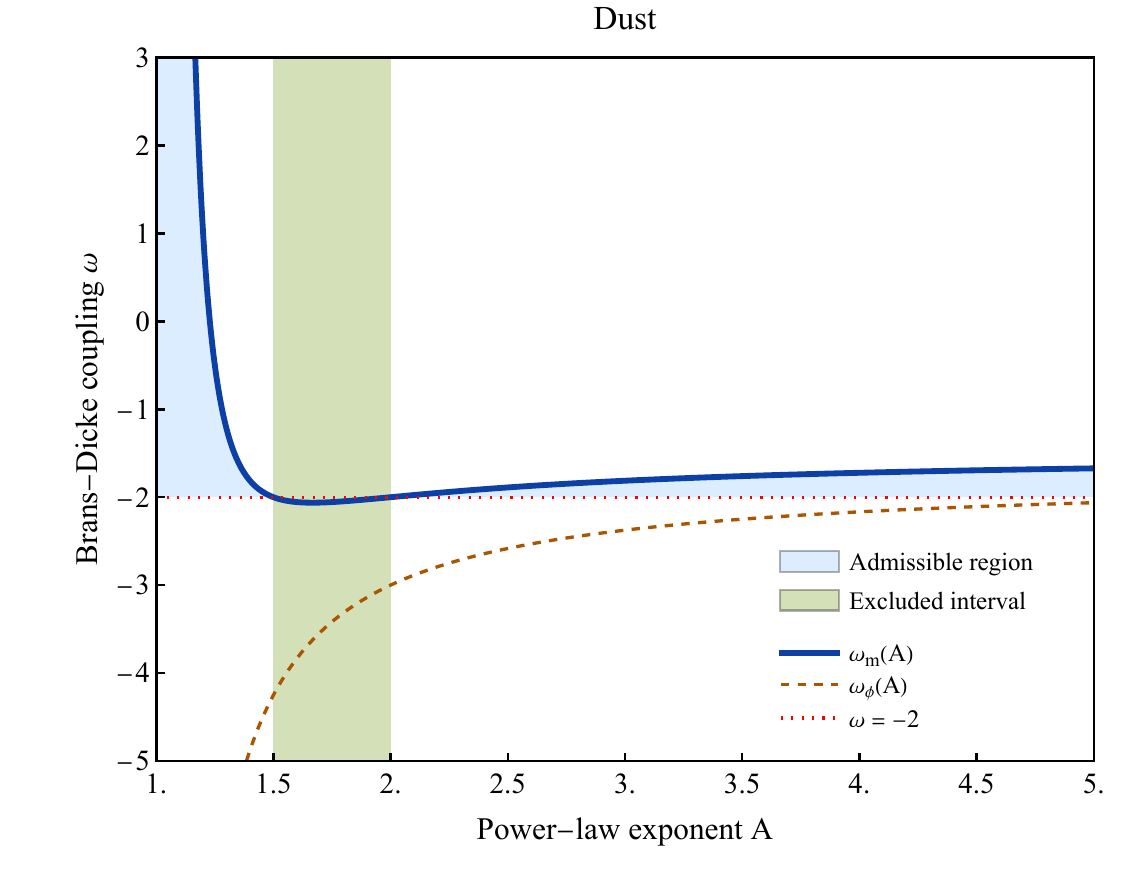}

\vspace{2mm}

\includegraphics[width=0.60\textwidth]{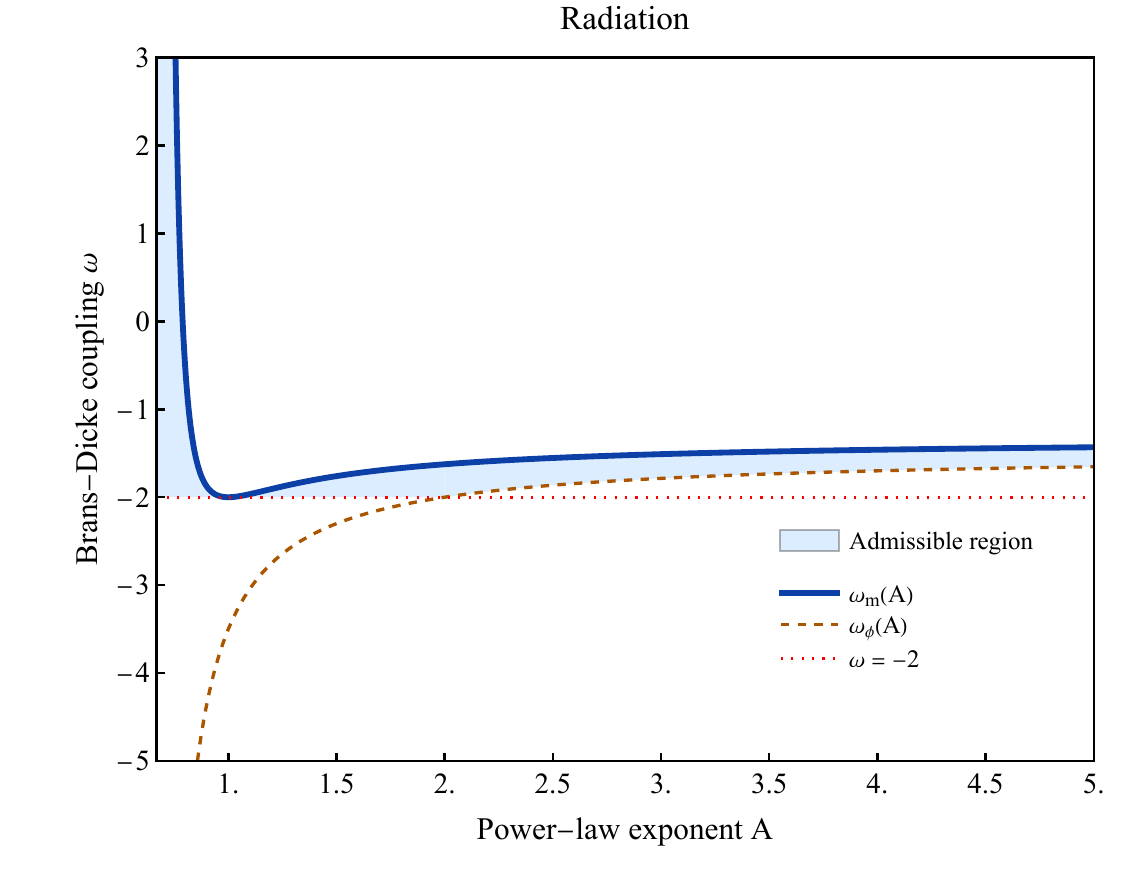}

\vspace{2mm}

\includegraphics[width=0.60\textwidth]{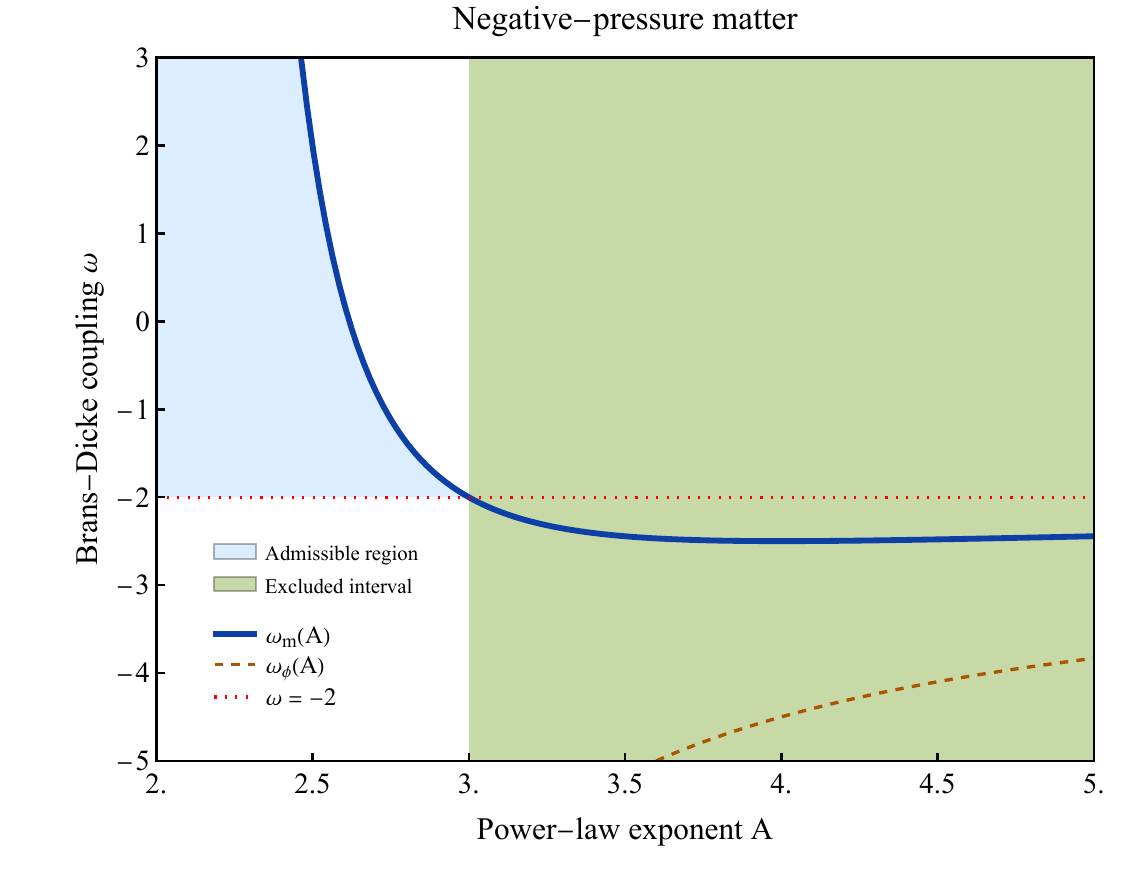}

\caption{Admissible regions in the $(A,\omega)$
plane for the three ordinary-matter sources.}
\label{bd_parameter_space}
\end{figure}

\paragraph{\textbf{Admissible regions in parameter space:}}
Figure~\ref{bd_parameter_space} illustrates the admissible regions in the
$(A,\omega)$ plane for dust ($W_{\rm m}=0$),
radiation ($W_{\rm m}=1/2$), and a representative
negative-pressure fluid ($W_{\rm m}=-1/2$),
complementing the analytical results in Table~\ref{matter_dynamical_classification}.
The light-blue regions satisfy $A>0$,
$B=2-2A(1+W_{\rm m})<0$, $0<M<A^2$, and
$\omega>-2$. For $\phi_0>0$, these conditions
ensure $\rho_{\rm m}>0$ and $\rho_\phi>0$
in Formulation I and allow $\widetilde{W}_\phi$
to cross the phantom divide with
$\widetilde{\rho}_\phi(t_c)>0$ in Formulation II.

The solid blue and dashed orange curves represent
$\omega_{\rm m}(A)$ and $\omega_\phi(A)$,
respectively, defined in Eq.~\eqref{critical_omega}, while the
dotted red lines indicate $\omega=-2$.
According to  Eq.~\eqref{admissibility_combined_omega}, the admissible coupling
interval is
$\max\{-2,\omega_\phi\}<\omega<\omega_{\rm m}$.

The green bands highlight the intervals of $A$
for which this coupling interval is empty:
$3/2\leq A\leq 2$ for dust and $A\geq 3$
for the negative-pressure fluid.
For radiation, within $A>2/3$, only the isolated
value $A=1$ is excluded, and hence no green
band appears.
The condition $\omega>-2$ ensures a positive
scalar kinetic coefficient in the Einstein frame,
but does not by itself establish perturbative
stability. Only finite regions of the
$(A,\omega)$ plane are displayed.

\paragraph{\textbf{Early-time behavior and curvature singularity:}}

For the expanding solutions admitting a positive-density
effective phantom interval, $A>0$ and $B<0$.
As $t\to0^{+}$, the scale factor vanishes, whereas
both the Hubble parameter and the BD scalar field
diverge. Although the inverse scalar field
$1/\phi$ tends to zero, the initial curvature
singularity persists.

Indeed, the Kretschmann invariant for the spatially
flat $(2+1)$-dimensional power-law geometry is
\begin{equation}
\mathcal{K}
\equiv R_{\mu\nu\alpha\beta}R^{\mu\nu\alpha\beta}
=
\frac{4A^2}{t^4}
\left[2(A-1)^2+A^2\right].
\label{eq:Kretschmann-power-law}
\end{equation}
It therefore diverges as $t\to0^{+}$ for every
expanding solution with $A>0$.

In this limit, $\widetilde{\Omega}_m\to\infty$ and
$\widetilde{\rho}_{\phi}\to-\infty$, while
$\widetilde{W}_{\phi}\to W_m$.
The positive-density effective phantom regime
does not therefore extend back to the initial
singularity.

By contrast, at $t=t_\ast$,
$\widetilde{\rho}_\phi=0$ and
$\widetilde{W}_\phi$ diverges, while
$\widetilde{\rho}_\phi$,
$\widetilde{p}_\phi$, and the curvature
invariants remain finite.
Thus, neither $t=t_\ast$ nor the subsequent
phantom-divide crossing at $t=t_c$
corresponds to a curvature singularity.


\subsection{Energy conditions within Formulation II}
\label{EC_viewpointII}
\vspace{4pt}

We now examine the energy conditions within
Formulation II, using the definitions given
in Eqs.~(\ref{EC_NEC})--(\ref{EC_SEC}).
Since the ordinary matter sector remains unchanged,
its energy conditions coincide with those obtained
in Subse.~\ref{energy_conditions_I} and will not be repeated.

In what follows, we first investigate the energy
conditions for the effective BD scalar sector
and the total effective source.
We then examine the connection between the
scalar-sector energy conditions and the
effective phantom-divide crossing.
Finally, we compare the energy conditions
in the two formulations.

\subsubsection{Energy conditions for the BD scalar sector within Formulation\_II}
\label{EC_scalar_II_Sub}
\vspace{4pt}

 For the regular power-law solutions~\eqref{complete_power_law_solution},
the effective energy density~\eqref{tilde_scalar_density} and pressure~\eqref{tilde_scalar_pressure} can be rewritten as
\begin{eqnarray}\label{tilde_rho_x}
      \widetilde{\rho}_{\phi}
&=&\frac{1}{t^2}
\left[A^2-\frac{2A}{2-B}X(t)\right],\\\nonumber\\
\label{tilde_p_x}
\widetilde p_{\phi}
&=&\frac{1}{t^2}
\left[A(1-A)-\frac{2-B-2A}{2-B}X(t)\right],
\end{eqnarray}
where, for convenience, we introduce
\begin{equation}
X(t)\equiv \phi_0 F(A,B,\omega)t^B,
\label{X_EC_II}
\end{equation}

with $F(A,B,\omega)$ defined in Eq.~\eqref{EC_F}.
Since $t^{-2}>0$, the resulting energy
conditions reduce to the constraints
summarized in Table~\ref{EC_scalar_II}.

\begin{table}[htbp]
\centering
\caption{Energy conditions for the effective BD scalar
sector within Formulation II.}
\label{EC_scalar_II}

\renewcommand{\arraystretch}{1.5}
\begin{tabular}{ll}
\hline
\textbf{Condition} & \textbf{Constraints} \\
\hline
NEC & $X(t)\le A$ \\

WEC &
$\displaystyle X(t)\le A,\quad
\frac{X(t)}{2-B}\le\frac{A}{2}$ \\

DEC &
$\displaystyle X(t)\le A,\quad
A(2A-1)-\frac{(4A+B-2)X(t)}{2-B}\ge0$ \\

SEC &
$\displaystyle X(t)\le A,\quad
A(1-A)-\frac{(2-B-2A)X(t)}{2-B}\ge0$ \\
\hline
\end{tabular}
\end{table}

\subsubsection{Energy conditions for the total source within Formulation~II}
\label{EC_total_II}
\vspace{4pt}

For the exact power-law solutions~\eqref{complete_power_law_solution},
the total effective energy density and pressure
in Formulation II, defined below Eq.~\eqref{omega_representation_relation},
follow from Eqs.~\eqref{einstein_like_friedmann_1} and \eqref{einstein_like_friedmann_2} as
$\widetilde{\rho}_{\rm tot}=A^2/t^2$ and
$\widetilde{p}_{\rm tot}=A(1-A)/t^2$,
respectively.

For $\phi>0$, the energy conditions for the
total effective source coincide with those
obtained in Formulation I, as summarized
in Table~\ref{EC_total}.
In particular, accelerated power-law expansion
($A>1$) necessarily violates the total SEC
in both formulations.

\subsubsection{Energy conditions and effective phantom-divide crossing}
\label{EC_phantom_II}
\vspace{4pt}

The time dependence of the effective scalar-sector
energy conditions is closely related to the
phantom-divide crossing discussed in Sec.~\ref{einstein_like_power_law}.
In particular, Eqs.~\eqref{tilde_rho_x} and~\eqref{tilde_p_x} yield
\begin{equation}
\widetilde{\rho}_{\phi}+\widetilde p_{\phi}
=
\frac{A-X(t)}{t^2},
\label{NEC_scalar_phantom}
\end{equation}
where $X(t)$ is defined in
Eq.~\eqref{X_EC_II}.

In the positive-density domain
($\widetilde{\rho}_\phi>0$), the identity
$1+\widetilde{W}_\phi=
(\widetilde{\rho}_\phi+\widetilde{p}_\phi)/
\widetilde{\rho}_\phi$ implies that
\begin{equation}
\widetilde W_{\phi}<-1
\quad\Longleftrightarrow\quad
X(t)>A
\quad\Longleftrightarrow\quad
\widetilde{\rho}_{\phi}+\widetilde p_{\phi}<0.
\label{phantom_NEC_equivalence}
\end{equation}
Thus, in the positive-density domain,
phantom-like behavior of the effective scalar
sector is equivalent to violation of its NEC.

For $F>0$, the scalar NEC is saturated when
$X(t)=A$, corresponding to
$t_{\rm NEC}=[A/(\phi_0F)]^{1/B}$.
Using $M=2AF/(2-B)$ and Eq.~\eqref{power_law_tilde_omegas}, we obtain
$\widetilde{\Omega}_m(t_{\rm NEC})=2/(2-B)$.
Comparison with Eq.~\eqref{Omega_Tau_c} shows that, within
the positive-density phantom-crossing branch,
the saturation of the scalar NEC coincides
with the phantom-divide crossing, i.e.,
$t_{\rm NEC}=t_c$.

For $B<0$ and $F>0$, $X(t)$ decreases
monotonically with cosmic time.
Accordingly, the scalar NEC is violated
for $t<t_{\rm NEC}$, saturated at
$t=t_{\rm NEC}$, and strictly satisfied
for $t>t_{\rm NEC}$.

Importantly, violation of the scalar NEC within
Formulation II does not imply violation of the
total NEC, since
$\widetilde{\rho}_{\rm tot}
+\widetilde{p}_{\rm tot}=A/t^2>0$ for $A>0$.
Moreover, $\dot{H}=-A/t^2<0$, excluding
superacceleration throughout the expanding
power-law family.
Thus, effective phantom-like behavior and
scalar NEC violation are compatible with
a cosmological background satisfying the
total NEC and undergoing no superacceleration.
This distinction reflects the different roles
of the effective scalar sector and the total
effective source in the Einstein-like
decomposition.


The physical interpretation of the effective
phantom regime can be further clarified through the
conservation equation of the redefined scalar sector.
For an expanding universe with
$\widetilde{\rho}_{\phi}>0$, the phantom condition
$\widetilde{W}_{\phi}<-1$ implies
$\dot{\widetilde{\rho}}_{\phi}>0$.
For the phantom-crossing branch considered here,
$\dot{\widetilde{\rho}}_{\phi}=0$ at $t=t_c$,
whereas $\dot{\widetilde{\rho}}_{\phi}<0$
in the subsequent nonphantom regime.
Hence, the crossing coincides with the maximum
of the effective scalar energy density.

This behavior is associated with the
redistribution of the nonminimal-coupling contributions
between the effective cosmological sectors.
It does not require a negative fundamental scalar
kinetic coefficient or a superaccelerating background.
Nevertheless, positivity of the scalar kinetic
coefficient alone does not establish full
perturbative stability.

\begin{figure}[!htbp]
\centering

\resizebox{\linewidth}{!}{%
    \begin{tikzpicture}[
    >=Stealth,
    font=\small,
    stage/.style={draw, rounded corners=2pt,
        align=center, inner sep=5pt, minimum height=2.70cm, anchor=north},
    event/.style={align=center, font=\footnotesize,
        inner sep=3pt}
]
\definecolor{earlycol}{RGB}{165,65,58}
\definecolor{phantomcol}{RGB}{111,63,155}
\definecolor{latecol}{RGB}{0,112,105}
\definecolor{boundarycol}{RGB}{45,90,150}

\node[stage, draw=earlycol, fill=earlycol!7,
      text width=3.25cm] at (2.35,6.35)
    {\textbf{Negative-density}\\\textbf{regime}\\[2pt]
     $0<t<t_*$, $\widetilde{\rho}_\phi<0$\\[2pt]
     Initial curvature\\singularity:\\
     $a\to0$, $H,\phi,\mathcal K\to\infty$\\
     $\widetilde\rho_\phi\to-\infty$,
     $\widetilde W_\phi\to W_m$};
\node[stage, draw=phantomcol, fill=phantomcol!8,
      text width=3.45cm] at (6.45,6.35)
    {\textbf{Effective phantom}\\\textbf{regime}\\[3pt]
     $t_*<t<t_c$\\[2pt]
     $\widetilde{\rho}_\phi>0$, $\widetilde W_\phi<-1$\\[2pt]
     $\dot{\widetilde{\rho}}_\phi>0$};
\node[stage, draw=latecol, fill=latecol!8,
      text width=4.05cm] at (11.1,6.35)
    {\textbf{Effective nonphantom}\\\textbf{regime}\\[3pt]
     $t>t_c$\\[2pt]
     $\widetilde{\rho}_\phi>0$, $\widetilde W_\phi>-1$\\[2pt]
     $\dot{\widetilde{\rho}}_\phi<0$};

\fill[phantomcol!10] (4.4,2)
    .. controls (5.5,2.95) and (7.0,3.45) .. (8.5,3.45)
    -- (8.5,2) -- cycle;
\fill[latecol!10] (8.5,3.45)
    .. controls (10,3.45) and (11.8,2.55) .. (13.5,2.24)
    -- (13.5,2) -- (8.5,2) -- cycle;
\draw[->,thick] (0.55,2) -- (14.0,2)
    node[below left=2pt] {$t$};
\draw[earlycol,thick,dashed,->] (4.4,2)
    .. controls (3.3,1.67) and (1.7,1.25) .. (1.0,0.28);
\draw[phantomcol,very thick] (4.4,2)
    .. controls (5.5,2.95) and (7.0,3.45) .. (8.5,3.45);
\draw[latecol,very thick,->] (8.5,3.45)
    .. controls (10,3.45) and (11.8,2.55) .. (13.5,2.24);
\node[phantomcol,above] at (6.0,2.95) {$\widetilde\rho_\phi(t)$};

\draw[earlycol,thick,densely dashed] (0.7,0.15)--(0.7,3.18);
\draw[boundarycol,thick,densely dashed] (4.4,1.75)--(4.4,3.65);
\draw[latecol,thick,densely dashed] (8.5,1.75)--(8.5,3.65);
\fill[earlycol] (0.7,2) circle (2pt);
\fill[boundarycol] (4.4,2) circle (2pt);
\fill[latecol] (8.5,2) circle (2pt);
\fill[latecol] (8.5,3.45) circle (2pt);
\node[event,earlycol,above right,font=\large]
    at (0.7,2.1) {$t\to0^{+}$};

\node[event,boundarycol,below,font=\large]
    at (4.4,1.75) {$t_{\ast}$};

\node[event,latecol,below,font=\large]
    at (8.5,1.75) {$t_c$};

\node[event,text=boundarycol,text width=3.55cm]
    at (4.8,0.65)
    {\textbf{Zero-density boundary}\\
    $\widetilde{\rho}_\phi=0$;
    $\widetilde{W}_\phi$ undefined\\
    Regular geometry};
\node[event,text=latecol,text width=4.15cm] at (9.1,0.40)
    {\textbf{Phantom-divide crossing}\\
     $\widetilde W_\phi=-1$, $\dot{\widetilde\rho}_\phi=0$\\
     Maximum of $\widetilde\rho_\phi$; scalar NEC saturated\\
     Regular geometry};
\node[draw=black!45,fill=black!3,rounded corners=2pt,
      align=center,text width=12.8cm,inner sep=5pt]
      at (7.25,-0.95)
    {$q=1/A-1>-1$ remains constant;
     no superacceleration occurs.\\
     The background geometry is identical in both formulations.};
\end{tikzpicture}%
}

\caption{Schematic evolution of the conserved effective
BD scalar sector for $A>0$, $B<0$, and $\rho_{\rm m}>0$.
The curve and temporal intervals are not drawn to scale.}

\label{scalar-evolution}
\end{figure}
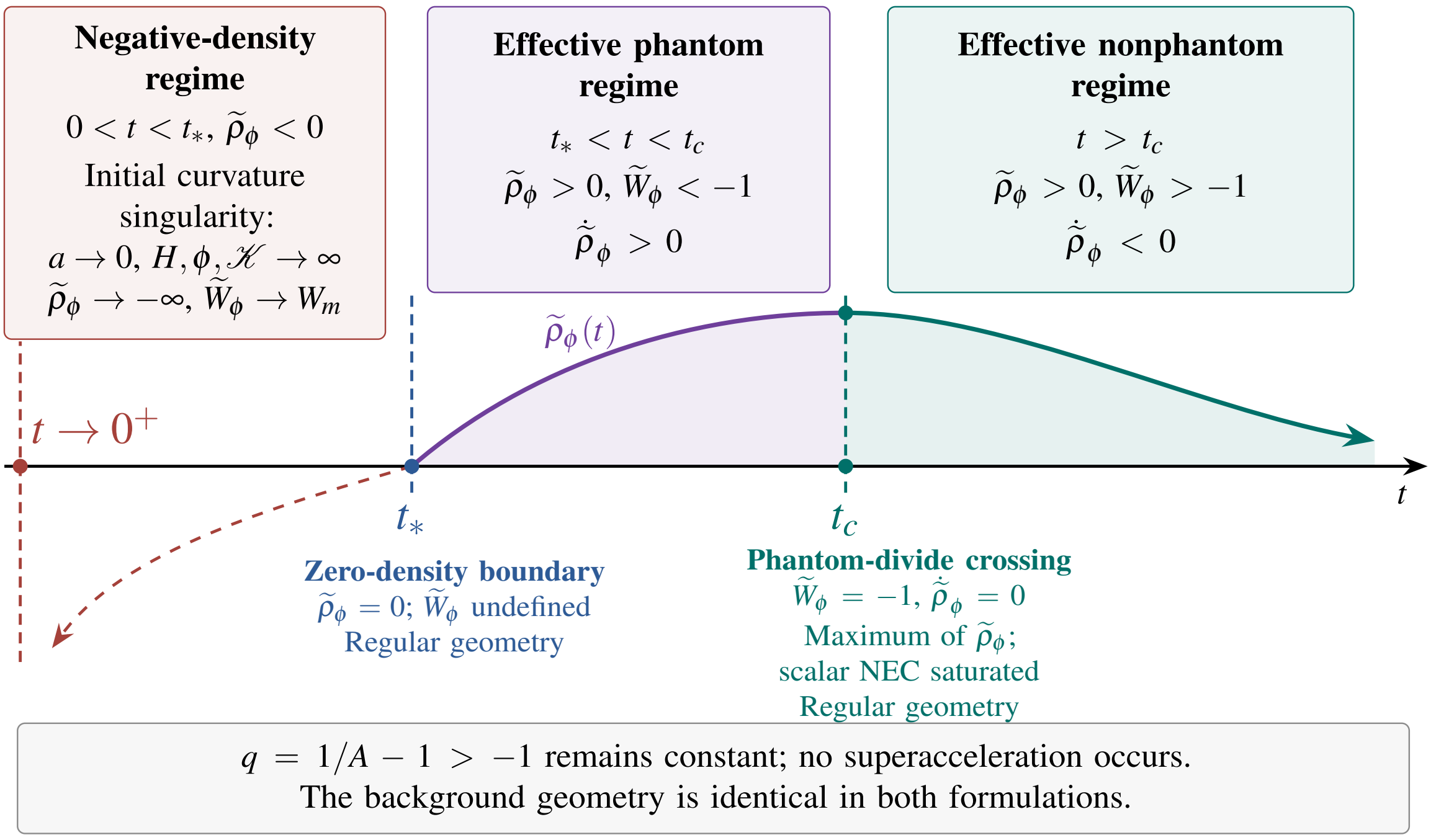

Figure~\ref{scalar-evolution} schematically
illustrates the temporal evolution of the conserved
effective scalar sector for expanding power-law
solutions with $A>0$, $B<0$, and positive ordinary-matter
density. It distinguishes the initial curvature
singularity, the zero-density boundary at $t=t_*$,
and the regular phantom-divide crossing at $t=t_c$,
where the effective scalar energy density reaches
its maximum. Throughout these stages, the background
deceleration parameter remains constant and no
superacceleration occurs.

\subsubsection{Comparison of energy conditions in the two formulations}
\label{EC_comparison}
\vspace{4pt}

Although both formulations describe the same
underlying cosmological solutions, the energy
conditions associated with their effective scalar
sectors are generally different.

Within Formulation I, the scalar-sector energy
conditions depend only on the constant parameters
$A$, $B$, and $\omega$, whereas in Formulation II
they involve the time-dependent quantity $X(t)$.
For instance, as shown in Tables~\ref{EC_scalar}
and~\ref{EC_scalar_II}, the scalar NEC requires
$F\leq A$ in Formulation I and $X(t)\leq A$
in Formulation II.
Consequently, its satisfaction or violation may
change during cosmic evolution in Formulation II,
whereas its status remains fixed along a given
power-law solution in Formulation I.

Despite this difference, the energy conditions
associated with the total effective source impose
identical constraints on $A$ in both formulations,
as summarized in Table~\ref{EC_total}.
In particular, accelerated power-law expansion
($A>1$) necessarily violates the total SEC,
while the remaining energy conditions are satisfied.

More generally, the equivalence of the total-source
energy conditions can be established directly at
the tensorial level.
The total effective energy--momentum tensors
in the two formulations are related by
\begin{equation}
    T_{\mu\nu}^{\rm tot}
    =\phi\,\widetilde{T}_{\mu\nu}^{\rm tot}.
    \label{total_EMT_equivalence}
\end{equation}
Since both formulations are defined within the
same Jordan frame, the strictly positive rescaling
factor $\phi$ preserves all standard algebraic
energy conditions associated with the total
effective source.

For the cosmological perfect-fluid description,
Eq.~(\ref{total_EMT_equivalence}) yields
\begin{equation}
\rho_{\rm tot}
=\phi(t)\widetilde{\rho}_{\rm tot},
\qquad
p_{\rm tot}
=\phi(t)\widetilde{p}_{\rm tot}.
\label{total_sources_relation}
\end{equation}
Consequently,
$\rho_{\rm tot}\pm p_{\rm tot}
=\phi(\widetilde{\rho}_{\rm tot}
\pm\widetilde{p}_{\rm tot})$.
For $\phi>0$, the signs of all density and pressure
combinations entering the energy conditions
are preserved.
The corresponding conditions for a perfect-fluid
source in $(2+1)$ dimensions are summarized in
Table~\ref{total_energy_conditions_comparison}.

\begin{table}[htbp]
\centering
\caption{Energy conditions for the total effective
perfect-fluid source in the two formulations
in $(2+1)$ dimensions.}
\label{total_energy_conditions_comparison}
\small
\begin{tabular}{lcc}
\hline
Energy condition & Formulation I & Formulation II \\
\hline

NEC &
$\rho_{\rm tot}+p_{\rm tot}\geq 0$ &
$\widetilde{\rho}_{\rm tot}
+\widetilde{p}_{\rm tot}\geq 0$ \\[4pt]

WEC &
$\rho_{\rm tot}\geq 0$, NEC &
$\widetilde{\rho}_{\rm tot}\geq 0$, NEC \\[4pt]

DEC &
$\rho_{\rm tot}\geq |p_{\rm tot}|$ &
$\widetilde{\rho}_{\rm tot}
\geq |\widetilde{p}_{\rm tot}|$ \\[4pt]

SEC &
$p_{\rm tot}\geq 0$, NEC &
$\widetilde{p}_{\rm tot}\geq 0$, NEC \\

\hline
\end{tabular}
\end{table}

The equivalence of the total-source
energy conditions is therefore a structural
consequence of the Einstein-like rearrangement
rather than an independent dynamical result.
It holds wherever $\phi>0$, irrespective of the
cosmological ansatz, the scalar potential,
or the ordinary-matter EoS.

The physically more informative
result is that the individual scalar-sector
energy conditions can differ between the two
formulations. In particular, the conserved
effective scalar component may undergo a
transition from NEC violation to NEC satisfaction,
while the total effective source continues to
satisfy the NEC and the background expansion
remains unchanged.
Thus, the two formulations provide complementary
effective descriptions of the same gravitational
dynamics.


\section{The large Brans--Dicke coupling parameter limit: \texorpdfstring{$\omega\to\infty$}{\omega\to\infty}}
\label{large_omega}
\vspace{4pt}

The recovery of general relativity (GR) in the
large-coupling limit $\omega\to\infty$ is a
well-known but subtle issue in BD gravity
\cite{banerjee1997does,faraoni1998omega,
faraoni1999illusions,brans2014jordan}.
In four spacetime dimensions, the conventional
expectation is that the BD scalar approaches
a constant and its dynamical contributions
to the gravitational field equations vanish.
However, the recovery of GR is not guaranteed.
In Ref.~\cite{banerjee1997does}, it was shown
that the large-$\omega$ limit need not reproduce
GR, emphasizing the role of the trace of the
ordinary-matter EMT.
Subsequently, the exceptional behavior associated
with trace-free matter, $T^{(\rm m)}=0$,
including vacuum and radiation-like sources,
and its relation to the conformal properties
of the theory was clarified
\cite{faraoni1998omega,faraoni1999illusions}.

A central issue is the asymptotic behavior of
the BD scalar field.
Even when $\phi$ approaches a constant $\phi_\ast$,
its kinetic contribution need not vanish.
In particular, a correction of order
$\omega^{-1/2}$ may leave a finite contribution
proportional to $\omega(\dot{\phi}/\phi)^2$,
preventing the recovery of the corresponding
GR equations.
In the presence of a scalar potential, the
combination $V(\phi)/(2\phi)$ may also contribute
an effective cosmological constant if it
approaches a finite, time-independent value.

In this section, we investigate the large-$\omega$
limit of the exact power-law solutions obtained
in Sec.~\ref{power_law}.
By requiring consistency with the corresponding
Friedmann equations of $(2+1)$-dimensional GR,
we derive the conditions for recovering GR
without imposing a particular asymptotic scaling
of the BD scalar field a priori.
We also examine whether the limiting cosmology
admits a nonvanishing effective cosmological
constant.
We first consider the nonvanishing-potential
case and subsequently examine the potential-free
case.

\subsection{The nonvanishing-potential case:
General-relativistic consistency of the exact power-law solutions}
\vspace{4pt}

We first examine the large-$\omega$ limit of
the exact power-law solutions in the presence
of a nonvanishing scalar potential.
To this end, we compare their limiting behavior
with the corresponding Friedmann equations
of $(2+1)$-dimensional GR with a cosmological
constant.

To identify the conditions for a regular GR limit,
suppose that the BD scalar approaches a finite
positive constant $\phi_\ast$ and that all its
derivative contributions to the gravitational
field equations vanish, including the
$\omega$-weighted kinetic term.
Assuming regular limits for the cosmological
variables, Eqs.~\eqref{3D_Friedmann}
and~\eqref{3D_acceleration} then reduce to
\begin{align}
H_\ast^2 &=
\frac{\rho_\ast}{\phi_\ast}
+\Lambda_\ast,
\label{Fri_eq_GR}\\
\dot H_\ast+H_\ast^2 &=
-\frac{p_\ast}{\phi_\ast}
+\Lambda_\ast,
\label{Acc_eq_GR}
\end{align}
where $\rho_\ast$ and $p_\ast$ denote the limiting
energy density and pressure of ordinary matter,
respectively, and
\begin{equation}
\Lambda_\ast\equiv
\lim_{\omega\to\infty}
\frac{V_\omega(\phi_\omega)}{2\phi_\omega}
\end{equation}
must be finite and independent of cosmic time.
The ordinary-matter conservation equation
retains its usual form,
$\dot{\rho}_\ast+2H_\ast(\rho_\ast+p_\ast)=0$.

Subtracting Eq.~\eqref{Fri_eq_GR}
from Eq.~\eqref{Acc_eq_GR} yields
\begin{equation}
\dot H_\ast=
-\frac{1}{\phi_\ast}
(\rho_\ast+p_\ast).
\label{GR_consistency}
\end{equation}
This relation provides a consistency condition
independent of the cosmological constant.

We consider the generic nonvanishing-potential
branch of the exact power-law
solutions~\eqref{complete_power_law_solution},
with $B\neq0,2$.
The ordinary-matter EoS parameter
$W_{\rm m}\neq-1$ and the positive normalization
constants $a_0$ and $\phi_0$ are held fixed,
whereas the exponents $A$, $B$, and $n$,
as well as the amplitudes $M$ and $U$,
may depend on $\omega$.
Consequently, we allow for a family of
$\omega$-dependent scalar potentials,
rather than restricting the analysis
to a fixed potential.

The scaling relations~\eqref{reconstructed_indices}
can therefore be written as
\begin{equation}
A(\omega)=\frac{2-B(\omega)}{2(1+W_{\rm m})},
\qquad
n(\omega)=1-\frac{2}{B(\omega)}.
\label{potential_AB}
\end{equation}
Substituting Eq.~\eqref{potential_AB}
into Eqs.~\eqref{matter_amplitude}
and~\eqref{potential_amplitude} yields
\begin{align}
M(\omega)
&=
\frac{1}{(1+W_{\rm m})^2}
+\frac{(3+2W_{\rm m})B(1-B)}
{2(1+W_{\rm m})^2}
-\frac{\omega B^2}{1+W_{\rm m}},
\label{potential_M}\\
U(\omega)
&=
\frac{B}{2(1+W_{\rm m})^2}
\left[
4W_{\rm m}-2+3B
+2(1-W_{\rm m}^2)\omega B
\right],
\label{potential_U}
\end{align}
where $B=B(\omega)$.

For the present power-law family, the requirement
that the BD scalar approach a finite, positive,
time-independent value is equivalent to
\begin{equation}
B(\omega)\longrightarrow0,
\qquad
\phi_\omega(t)\longrightarrow\phi_\ast=\phi_0,
\label{potential_Blimit}
\end{equation}
as $\omega\to\infty$ for fixed $t>0$.

Suppose that the matter amplitude admits a finite
limit $M_\ast$. The limiting matter density and
Hubble parameter are then given by
$\rho_\ast(t)=\phi_0 M_\ast t^{-2}$
and $H_\ast(t)=A_\ast/t$, respectively.
Substituting these expressions, together with
$p_\ast=W_{\rm m}\rho_\ast$,
into Eq.~\eqref{GR_consistency} yields
$A_\ast=(1+W_{\rm m})M_\ast$.
Combining this relation with
Eq.~\eqref{potential_AB} in the limit $B\to0$,
we obtain
\begin{equation}
A_\ast=\frac{1}{1+W_{\rm m}},
\qquad
M_\ast=\frac{1}{(1+W_{\rm m})^2}.
\label{potential_Alimit}
\end{equation}
An expanding GR limit ($A_\ast>0$) therefore
requires $W_{\rm m}>-1$.

Given that $B(\omega)\to0$,
consistency between Eqs.~\eqref{potential_M}
and~\eqref{potential_Alimit} requires
\begin{equation}
\lim_{\omega\to\infty}\omega B^2(\omega)=0.
\label{potential_kinetic_condition}
\end{equation}

Thus, the suppression of the scalar kinetic
contribution follows from the compatibility
of the exact BD solutions with the reduced
GR equations, rather than being imposed
as an independent assumption.

Equivalently, the scalar-field exponent
$B(\omega)$ must vanish faster than
$\omega^{-1/2}$ as $\omega\to\infty$.
For instance, if $B(\omega)\sim\beta\omega^{-p}$
with $\beta\neq0$, the conventional GR limit
requires $p>1/2$.
At the critical scaling $p=1/2$, the scalar
field approaches a constant, but its kinetic
contribution remains nonzero, preventing
the recovery of the corresponding GR equations.

We next determine the limiting cosmological
constant. Substituting the limiting power-law
solution into Eq.~\eqref{Fri_eq_GR} yields
$A_\ast^2/t^2=M_\ast/t^2+\Lambda_\ast$.
Since Eq.~\eqref{potential_Alimit} implies
$A_\ast^2=M_\ast$, we obtain
\begin{equation}
\Lambda_\ast=0.
\label{potential_Lambda}
\end{equation}

This result is independently confirmed by the
temporal scaling of the scalar potential.
Using $B(n-1)=-2$, the potential contribution
along the exact solutions takes the form
$V_\omega(\phi_\omega(t))/(2\phi_\omega(t))
=U(\omega)/(2t^2)$.
Equations~\eqref{potential_Blimit}
and~\eqref{potential_kinetic_condition},
together with Eq.~\eqref{potential_U},
imply $U(\omega)\to0$.

More generally, the fixed $t^{-2}$ dependence
precludes a nonzero limiting cosmological
constant within this power-law family.
Indeed, the equality
$\lim_{\omega\to\infty}U(\omega)=2\Lambda_\ast t^2$
can hold at two distinct positive times only
if $\Lambda_\ast=0$, since $U(\omega)$ is
independent of cosmic time.
This obstruction is therefore independent
of the condition $\omega B^2\to0$.

The conditions obtained above are also sufficient
for the recovery of the GR gravitational equations
within this power-law family.
Indeed, the exact solutions satisfy
$\dot{\phi}_\omega/\phi_\omega=B/t$,
$\ddot{\phi}_\omega/\phi_\omega=B(B-1)/t^2$,
and $\omega(\dot{\phi}_\omega/\phi_\omega)^2
=\omega B^2/t^2$.
All scalar derivative contributions vanish
at fixed $t>0$ when $B(\omega)\to0$ and
$\omega B^2(\omega)\to0$.
Together with the vanishing potential contribution,
this ensures the recovery of
Eqs.~\eqref{Fri_eq_GR} and~\eqref{Acc_eq_GR}
with $\Lambda_\ast=0$ and $\phi_\ast=\phi_0$.
The resulting GR cosmological solution is
\begin{equation}
a_\ast(t)=a_0t^{1/(1+W_{\rm m})},
\qquad
\rho_\ast(t)=
\frac{\phi_0}{(1+W_{\rm m})^2t^2}.
\label{potential_GR_solution}
\end{equation}

The KG equation is also consistent
with this limit. For the exact power-law solutions,
its left-hand side is given by
$\ddot{\phi}_\omega+2H_\omega\dot{\phi}_\omega
=\phi_0 B(B-1+2A)t^{B-2}$,
which vanishes as $B(\omega)\to0$ at fixed $t>0$.
Since the KG equation is satisfied
at every admissible finite value of $\omega$,
its right-hand side necessarily has the same
vanishing limit.

An explicit example illustrating this behavior
is obtained by choosing $B(\omega)=\beta/\omega$,
with $\beta\neq0$, for sufficiently large
positive $\omega$.
The scaling relations then yield
$A(\omega)=(2-\beta/\omega)/[2(1+W_{\rm m})]$
and $n(\omega)=1-2\omega/\beta$, while
$\omega B^2=\beta^2/\omega\to0$.
The potential amplitude is generally nonzero
at finite coupling but vanishes as
$\omega\to\infty$.
Thus, a nonvanishing potential at finite
coupling does not necessarily obstruct
the recovery of GR.

It is important, however, that the potential
exponent $n(\omega)$ varies in this construction.
The resulting limit therefore concerns a family
of exact solutions with coupling-dependent
power-law potentials, rather than a single BD
theory with a fixed potential function.

The exceptional branches discussed in
Sec.~\ref{exceptional_branches} do not alter
this conclusion.
Within the scaling branch considered here,
$W_m=-1$ implies $B=2$, for which
$\phi\propto t^2$, precluding the regular
constant-scalar limit.
For $B=0$, the scalar field is already constant,
but the gravitational equations require
$V(\phi_0)=0$ for a nonstatic power-law solution.
Thus, neither branch provides a counterexample
to the vanishing limiting cosmological constant.

We conclude that, within the generic expanding
power-law branch with fixed $W_{\rm m}>-1$
and positive, coupling-independent normalization
constants, the condition
$\omega B^2(\omega)\to0$ is both necessary
and sufficient for recovering the conventional
GR gravitational equations at the background level.
The vanishing of the effective cosmological
constant follows from the power-law structure
of these solutions and should not be interpreted
as a general obstruction to recovering GR
with a nonzero cosmological constant
in BD gravity.

We now turn to the potential-free case,
for which the dependence of the power-law
exponents on the BD coupling parameter
can be determined explicitly.


\subsection{The potential-free case: Recovery of general relativity}
\label{large_omega_zero_potential}
\vspace{4pt}

We now examine the large-$\omega$ behavior
of the exact power-law solutions in the
potential-free case, $V(\phi)=0$.
These solutions constitute a particular
subfamily of the general exact solutions
given in Eq.~\eqref{complete_power_law_solution},
obtained by imposing $U=0$.

As in the preceding subsection, the
ordinary-matter EoS parameter $W_{\rm m}$
and the positive normalization constants
$a_0$ and $\phi_0$ are held fixed, whereas
the power-law exponents $A$ and $B$
may depend on $\omega$.

Within the generic power-law branch
($B\neq0,2$), imposing $U=0$ in
Eq.~\eqref{potential_amplitude} yields
$2A(2-3A)+\omega B(4A+B-2)=0$.
Using the scaling relation
$B=2-2A(1+W_{\rm m})$ from
Eq.~\eqref{reconstructed_indices}
and restricting our attention to the
expanding branch ($A>0$), we obtain
\begin{align}
A(\omega)
&=
\frac{2[1+\omega(1-W_{\rm m})]}
{3+2\omega(1-W_{\rm m}^2)},
\label{large_omega_A}\\
B(\omega)
&=
\frac{2(1-2W_{\rm m})}
{3+2\omega(1-W_{\rm m}^2)},
\label{large_omega_B}
\end{align}
provided that $3+2\omega(1-W_{\rm m}^2)\neq0$.

Equations~\eqref{large_omega_A}
and~\eqref{large_omega_B} characterize
the generic potential-free subfamily,
for which the power-law exponents are
uniquely determined by $\omega$ at fixed
$W_{\rm m}$.

The normalized matter amplitude follows from
Eq.~\eqref{algebraic_friedmann} with $U=0$ as
$M(\omega)=A^2(\omega)+2A(\omega)B(\omega)
-\omega B^2(\omega)/2$.

In the following analysis, we exclude the
exceptional branches $B=0$ and $B=2$,
as well as the special EoS values
$W_{\rm m}=\pm1$.
In particular, radiation in two spatial
dimensions ($W_{\rm m}=1/2$), characterized
by a traceless ordinary-matter EMT,
$T^{(\rm m)}=-\rho_{\rm m}+2p_{\rm m}=0$,
corresponds to the constant-scalar branch,
as follows from Eq.~\eqref{large_omega_B}.
The corresponding GR cosmological solution
is therefore admitted even at finite values
of the BD coupling parameter.

For fixed $W_{\rm m}\neq\pm1$,
Eqs.~\eqref{large_omega_A}
and~\eqref{large_omega_B} yield
$A(\omega)\to1/(1+W_{\rm m})$
and $B(\omega)\to0$ as $\omega\to\infty$.
An expanding limit therefore requires
$W_{\rm m}>-1$.
Consequently, at every fixed $t>0$,
the scale factor approaches
$a_\ast(t)=a_0t^{1/(1+W_{\rm m})}$,
while the BD scalar approaches
$\phi_\ast=\phi_0$.

More importantly, Eq.~\eqref{large_omega_B}
implies $B(\omega)=O(\omega^{-1})$,
so that $\omega B^2(\omega)=O(\omega^{-1})\to0$.
Hence, the condition~\eqref{potential_kinetic_condition}
derived in the preceding subsection is
automatically satisfied, and all scalar
derivative contributions to the gravitational
equations vanish in the large-$\omega$ limit.

The normalized matter amplitude consequently
approaches $M_\ast=1/(1+W_{\rm m})^2$,
and the limiting matter density is precisely
that given in Eq.~\eqref{potential_GR_solution}.
The gravitational equations thus reduce to
Eqs.~\eqref{Fri_eq_GR} and~\eqref{Acc_eq_GR}
with $\Lambda_\ast=0$ and $\phi_\ast=\phi_0$.

The KG equation~\eqref{3D_scalar}
is also consistent with this limit.
Its left-hand side vanishes as $B(\omega)\to0$,
whereas its right-hand side vanishes owing
to the factor $(\omega+2)^{-1}$ and the
finiteness of the ordinary-matter variables.
Since the matter conservation
equation~\eqref{3D_continuity} remains unchanged,
the complete GR background cosmological
system is recovered.

Thus, within the regular expanding
potential-free power-law subfamily,
the GR limit emerges directly from the
coupling-dependent behavior of the exact
BD solutions, without assuming a constant
scalar field a priori.
This result is specific to the solution
subfamily considered here and does not
establish the universal recovery of GR
in BD gravity.


\section{Dimensional Correspondences in
Brans--Dicke Gravity}
\label{KK_BD}
\vspace{4pt}

Scalar--tensor theories of gravity are closely
related to higher-dimensional gravitational
theories through dimensional reduction, see~\cite{overduin1997kaluza,Faraoni2004,bamba2015kaluza,
rasouli2022noncompactified,stavrinos2025modified} and references therein.
In this section, we first revisit the classical
correspondence between KK theory~\cite{kaluza1921unitatsproblem,klein1926quantentheorie} and
BD gravity~\cite{Brans1962}. We then discuss the connection between
three-dimensional BD gravity and its
higher-dimensional counterpart within the framework
of modified Brans--Dicke theory (MBDT).
Motivated by these connections and the exact
three-dimensional cosmological solutions obtained
in this work, we finally formulate an inverse
dimensional reconstruction problem as a possible
direction for future investigations.

\subsection{From Kaluza--Klein theory to
three-dimensional Brans--Dicke gravity}
\label{KK_correspondence}
\vspace{4pt}

The KK correspondence provides a
geometrical interpretation of the BD scalar field
in terms of the extra-dimensional metric.
Under suitable assumptions, the dimensional
reduction of higher-dimensional GR
leads to a BD theory with a specific value of
the coupling parameter and a geometrically
induced scalar potential.

Following the dimensional reduction discussed in Ref.~\cite{rasouli2014modified} for a
$(D+d)$-dimensional spacetime, we consider
the corresponding construction for a
$(3+d)$-dimensional spacetime, where $d\geq1$
denotes the number of compact extra spatial
dimensions.

We begin with the higher-dimensional
Einstein--Hilbert action in the presence of
a cosmological constant $\widehat{\Lambda}$,
\begin{equation}
I_{3+d}=
\frac{1}{2\kappa_{3+d}}
\int d^{3+d}X\,\sqrt{-\widehat{g}}
\left(\widehat{R}-2\widehat{\Lambda}\right),
\label{KK_higher_action}
\end{equation}
where $\widehat{R}$ and $\kappa_{3+d}$ denote
the higher-dimensional Ricci scalar and
gravitational coupling constant, respectively.

We consider a block-diagonal metric of the form
\begin{equation}
d\widehat{s}^{\,2}
=
g_{\mu\nu}(x)dx^\mu dx^\nu
+b^2(x)\gamma_{ab}(y)dy^a dy^b,
\label{KK_metric}
\end{equation}
where $\mu,\nu=0,1,2$ and $a,b=1,\ldots,d$.
Here, $\gamma_{ab}(y)$ is a fixed Riemannian
metric on the compact internal space, whereas
$b(x)>0$ characterizes its overall size.
Thus, the internal metric is restricted to
a single volume degree of freedom, with
its shape degrees of freedom held fixed.

We assume that the internal space is compact
and without boundary, with constant sectional
curvature $k_\gamma=0,\pm1$ for $d\geq2$,
where the nonzero curvature is normalized
to unit magnitude.
Its Ricci scalar is therefore given by
\begin{equation}
R_\gamma=d(d-1)k_\gamma.
\label{KK_internal_curvature}
\end{equation}
Compact internal spaces with vanishing,
positive, and negative curvature can be
realized, for instance, by flat tori,
spheres, and compact hyperbolic manifolds,
respectively.
For $d=1$, the internal curvature
vanishes identically.

For the metric~\eqref{KK_metric}, the
higher-dimensional Ricci scalar can be
decomposed as
\begin{equation}
\widehat{R}
=
R^{(3)}
+\frac{R_\gamma}{b^2}
-2d\frac{\Box b}{b}
-d(d-1)\frac{(\nabla b)^2}{b^2},
\label{KK_Ricci}
\end{equation}
 where $(\nabla b)^2\equiv
g^{\mu\nu}\nabla_\mu b\nabla_\nu b$.
Here, $\nabla_\mu$ denotes the covariant
derivative associated with the
three-dimensional metric $g_{\mu\nu}$.
Moreover, the metric determinant satisfies
$\sqrt{-\widehat{g}}
=b^d\sqrt{-g}\sqrt{\gamma}$,
where $g=\det(g_{\mu\nu})$ and
$\gamma=\det(\gamma_{ab})$

Introducing the reference volume of the
compact internal space,
\begin{equation}
\mathcal{V}_\gamma
\equiv
\int d^dy\,\sqrt{\gamma},
\qquad
\kappa_3
\equiv
\frac{\kappa_{3+d}}{\mathcal{V}_\gamma},
\label{KK_volume}
\end{equation}
and integrating over the internal coordinates,
the action~\eqref{KK_higher_action} becomes
\begin{align}\nonumber
I_3
={}&
\frac{1}{2\kappa_3}
\int d^3x\,\sqrt{-g}
\Big[
b^dR^{(3)}
+R_\gamma b^{d-2}\\
&\quad
-2db^{d-1}\Box b
-d(d-1)b^{d-2}(\nabla b)^2
-2\widehat{\Lambda}b^d
\Big].
\label{KK_reduced_action}
\end{align}

Integrating the term containing $\Box b$
by parts and neglecting the resulting
boundary contribution, we obtain
\begin{align}
I_3
={}&
\frac{1}{2\kappa_3}
\int d^3x\,\sqrt{-g}
\Big[
b^dR^{(3)}
+d(d-1)b^{d-2}(\nabla b)^2
\nonumber\\
&\quad
+R_\gamma b^{d-2}
-2\widehat{\Lambda}b^d
\Big].
\label{KK_integrated_action}
\end{align}

We now identify the BD scalar field with
the normalized volume of the internal space, $\phi\equiv b^d$.
Consequently,
$(\nabla\phi)^2
=d^2b^{2d-2}(\nabla b)^2$, and the kinetic
contribution in Eq.~\eqref{KK_integrated_action}
can be expressed as
\begin{equation}
d(d-1)b^{d-2}(\nabla b)^2
=
\frac{d-1}{d}
\frac{(\nabla\phi)^2}{\phi}.
\label{KK_kinetic}
\end{equation}

The resulting three-dimensional effective
gravitational action therefore takes the
BD form
\begin{equation}
I_3=
\frac{1}{2\kappa_3}
\int d^3x\,\sqrt{-g}
\left[
\phi R^{(3)}
-\frac{\omega_{\rm KK}}{\phi}
(\nabla\phi)^2
-V_{\rm KK}(\phi)
\right],
\label{KK_BD_action}
\end{equation}
where comparison with the BD
action~\eqref{BD_action} yields
\begin{equation}
\omega_{\rm KK}=-\frac{d-1}{d}
\label{eq:omega_KK}
\end{equation}
and
\begin{align}
V_{\rm KK}(\phi)
&=
2\widehat{\Lambda}\phi
-R_\gamma\phi^{1-2/d}
\nonumber\\
&=
2\widehat{\Lambda}\phi
-d(d-1)k_\gamma\phi^{1-2/d}.
\label{KK_potential}
\end{align}

The coupling parameter in
Eq.~\eqref{eq:omega_KK} has the same
form as that obtained in the conventional
reduction from $(4+d)$ to four spacetime
dimensions~\cite{Faraoni2004}.
Within the dimensional reduction considered
here, in which only the volume of the internal
space is allowed to vary, the resulting BD
coupling parameter depends solely on the
number of internal dimensions, rather than
on the dimensionality of the external
spacetime.

For any finite positive integer $d$, the
induced coupling parameter satisfies
$-1<\omega_{\rm KK}\leq0$.
In particular, a single compact extra
dimension yields $\omega_{\rm KK}=0$,
whereas $\omega_{\rm KK}$ approaches $-1$
as $d\to\infty$.
Consequently, all coupling parameters
generated by this construction satisfy
the condition $\omega>-2$ required for
the positivity of the Einstein-frame
scalar kinetic coefficient in three
spacetime dimensions.

Equation~\eqref{KK_potential} also reveals
the geometrical origin of the effective
scalar interaction.
The higher-dimensional cosmological constant
generates a contribution linear in $\phi$,
whereas the curvature of the internal space
generates a power-law contribution.
The corresponding cases are summarized
in Table~\ref{KK_potential_cases}.

\begin{table}[htbp]
\centering
\caption{Geometrically induced scalar potentials.}
\label{KK_potential_cases}
\begin{tabular}{ll}
\toprule
Geometrical conditions & $V_{\rm KK}(\phi)$ \\
\midrule
$R_\gamma=0$, $\widehat{\Lambda}=0$
& $0$ \\[2pt]
$R_\gamma=0$, $\widehat{\Lambda}\neq0$
& $2\widehat{\Lambda}\phi$ \\[2pt]
$R_\gamma\neq0$, $\widehat{\Lambda}=0$
& $-R_\gamma\phi^{1-2/d}$ \\[2pt]
$R_\gamma\neq0$, $\widehat{\Lambda}\neq0$
& $2\widehat{\Lambda}\phi
-R_\gamma\phi^{1-2/d}$ \\
\bottomrule
\end{tabular}
\end{table}

Since the reduced action contains no independent
ordinary-matter sector, the following comparison
is restricted to the gravitational and scalar sectors.
It is worth emphasizing that the scaling relation
$n=1-2/B$, derived in Sec.~3, follows from matching
the temporal dependence of the nonvanishing
scalar potential with that of the geometric terms
and therefore remains valid in the absence
of ordinary matter.
Of particular relevance to the power-law
potentials considered in Sec.~\ref{power_law}
is the case of a curved internal space
in the absence of a higher-dimensional
cosmological constant.
For $d\geq2$, $k_\gamma\neq0$, and
$\widehat{\Lambda}=0$, the effective
potential takes the form
$V_{\rm KK}(\phi)=V_0\phi^n$, with
\begin{equation}
V_0=-R_\gamma=-d(d-1)k_\gamma,
\qquad
n=1-\frac{2}{d}.
\label{KK_potential_exponent}
\end{equation}

Thus, the sign of the potential amplitude
is opposite to that of the internal
curvature.
A positively curved compact internal space
induces a negative scalar potential,
whereas a negatively curved compact
internal space induces a positive scalar
potential.
For a flat internal space, the curvature
contribution to the scalar potential
vanishes identically.

Eliminating $d$ between
Eqs.~\eqref{eq:omega_KK}
and~\eqref{KK_potential_exponent}, we obtain
\begin{equation}
n=-1-2\omega_{\rm KK}.
\label{KK_n_omega}
\end{equation}
Moreover, using
$d=1/(1+\omega_{\rm KK})$, the potential
amplitude can be expressed as
\begin{equation}
V_0=
\frac{\omega_{\rm KK}}
{(1+\omega_{\rm KK})^2}k_\gamma.
\label{KK_V0_omega}
\end{equation}

Hence, within this particular geometrical
construction, the BD coupling parameter,
the scalar-potential exponent, and the
potential amplitude are not independent.
Their values are determined by the number
of compact extra dimensions and the
curvature of the internal space.

Table~\ref{KK_omega_values} illustrates
the induced BD coupling parameters and
the corresponding curvature-generated
potential exponents for different numbers
of compact extra dimensions.

\begin{table}[htbp]
\centering
\caption{BD coupling parameters and
curvature-induced potential exponents
from Kaluza--Klein compactification.}
\label{KK_omega_values}
\begin{tabular}{ccccc}
\toprule
$d$ & $3+d$ & $\omega_{\rm KK}$
& $n$ & $V_0/k_\gamma$ \\
\midrule
$1$ & $4$ & $0$ & -- & -- \\
$2$ & $5$ & $-1/2$ & $0$ & $-2$ \\
$3$ & $6$ & $-2/3$ & $1/3$ & $-6$ \\
$4$ & $7$ & $-3/4$ & $1/2$ & $-12$ \\
$5$ & $8$ & $-4/5$ & $3/5$ & $-20$ \\
$d\to\infty$ & $\to\infty$ & $\to-1$
& $\to1$ & $\to-\infty$ \\
\bottomrule
\end{tabular}

\smallskip
\begin{minipage}{0.95\linewidth}
\footnotesize
The last two columns refer to the
curvature-generated potential for
$\widehat{\Lambda}=0$ and $k_\gamma\neq0$.
For $d=1$, the internal curvature vanishes
identically.
\end{minipage}
\end{table}

By contrast, for a flat internal space
with $\widehat{\Lambda}\neq0$,
the induced potential is linear in $\phi$,
corresponding to $n=1$.
As follows from the scaling
relations~\eqref{reconstructed_indices},
this potential is incompatible with the
generic nonvanishing-potential power-law
branch investigated in the present work.
When both geometrical contributions are
nonzero, the resulting potential is a
sum of two distinct powers of $\phi$,
rather than a single power-law potential.

In the particular case of a single compact
extra dimension ($d=1$), the internal Ricci
scalar vanishes identically.
Consequently, in the absence of a
higher-dimensional cosmological constant,
the reduction of four-dimensional vacuum
GR yields three-dimensional
BD gravity with $\omega_{\rm KK}=0$
and $V_{\rm KK}(\phi)=0$.

The above construction therefore provides
a geometrical realization of a restricted
class of three-dimensional BD theories.
It does not, however, accommodate arbitrary
values of the BD coupling parameter or
general scalar potentials
within the metric ansatz considered here.
Moreover, the reduced action contains no
independent ordinary-matter sector, since
the starting theory contains only the
higher-dimensional gravitational field
and cosmological constant.

A broader higher-dimensional interpretation
of three-dimensional BD cosmologies can
be obtained by considering higher-dimensional
BD gravity with extra dimensions that need
not be compactified.


\subsection{Higher-dimensional interpretation within
modified Brans--Dicke theory}
\label{MBDT_correspondence}
\vspace{4pt}

A complementary geometrical interpretation of
three-dimensional BD gravity is provided by
\textit{modified Brans--Dicke theory} (MBDT)
\cite{rasouli2014modified}.
This framework can be regarded as an extension
of the induced-matter theory~\cite{wesson1999space,overduin1997kaluza,troisi2017higher}, originally developed
within higher-dimensional Einstein gravity,
to the framework of BD gravity in arbitrary
dimensions.

In contrast to the Kaluza--Klein construction
discussed in the preceding subsection, we start
from higher-dimensional vacuum BD gravity
without a cosmological constant or a scalar potential.
Moreover, the extra dimension need not be
compactified and may be large and noncompact.
The higher-dimensional metric and BD scalar
field are generally allowed to depend on
the extra coordinate.

For $D=3$, the reduction of the four-dimensional
BD field equations onto a hypersurface orthogonal
to the extra dimension yields an effective
three-dimensional BD theory containing
geometrically induced matter sources and
a scalar potential.
The BD scalar field is inherited from the
higher-dimensional theory rather than identified
with the volume of the internal space.
Furthermore, the BD coupling parameter is
a constant of the original theory, is not
determined by the number of extra dimensions,
and remains unchanged under dimensional
reduction.

The induced energy--momentum tensor can play
the role of ordinary matter in the effective
three-dimensional theory and satisfies the
corresponding covariant conservation law.
Nevertheless, its independent conservation
on the hypersurface does not imply that
its physical properties are independent
of the higher-dimensional geometry.
Both the induced matter content and the
scalar potential are
determined by the geometry and dynamics
of the higher-dimensional theory.
Consequently, neither the effective matter
sources nor the scalar potential can,
in general, be prescribed independently
of the higher-dimensional configuration.

The geometrical origin of the induced scalar
potential constitutes an important conceptual
feature of MBDT.
Although the original BD theory~\cite{BransDicke1961} contains
no scalar potential,
such a potential is frequently introduced
phenomenologically in its cosmological
extensions to account for inflation,
late-time accelerated expansion, or other
features of cosmic evolution consistent
with observational constraints.
Within MBDT, however, a scalar potential
can emerge naturally through dimensional
reduction without being introduced explicitly
into the higher-dimensional action.
This framework therefore offers a more
fundamental geometrical origin for both
the effective matter sources and the scalar potential.

In cosmological applications of MBDT,
the conventional procedure consists of
first obtaining solutions of the
higher-dimensional field equations and
subsequently restricting them to a
lower-dimensional hypersurface~\cite{rasouli2013kasner,rasouli2016exact, rasouli2019extended,rasouli2023noncompactified}.
The resulting induced quantities, including
the energy density, pressure, equation of
state, and scalar potential, are then
identified and physically interpreted
within the effective cosmological theory.
Their functional forms are thus constrained
by the higher-dimensional solutions rather
than specified a priori.


\section{Conclusions and Outlook}
\label{Concl}
\vspace{4pt}

The central motivation of this work was to
clarify the interplay between spacetime
dimensionality, scalar-field dynamics,
and ordinary matter in BD cosmology.
Rather than merely extending four-dimensional
solutions to a lower-dimensional setting,
we sought to distinguish genuinely
dimension-dependent features from those
inherent in the structure of scalar--tensor
gravity.
The absence of local propagating gravitational
degrees of freedom in three-dimensional
GR provided a particularly
instructive setting for investigating the
cosmological influence of an additional
scalar degree of freedom.
To this end, we developed a unified analytical
framework combining exact solutions,
effective-fluid descriptions, energy conditions,
the GR limit, and higher-dimensional
geometrical interpretations.

To establish the dynamical foundations of
this investigation, we derived the
three-dimensional BD cosmological equations
in the presence of ordinary matter and a
scalar potential.
We identified the dimensional dependence
of the scalar-field damping, the matter
conservation law, and the coupling of the
scalar field to the matter trace.
These differences established that the
lower-dimensional theory required an
independent treatment of its dynamical
and physical consistency conditions.

Motivated by the need for an analytical
description of the interplay between
matter, scalar-field evolution, and cosmic
expansion, we constructed a family of exact
cosmological solutions.
We established explicit relations between
the expansion and scalar-field exponents,
the ordinary-matter EoS parameter, and
the parameters of the scalar potential.
This parametrization enabled us to investigate
the physical properties of the solutions
without relying on numerical integration
of the background equations.

We also identified and separately investigated
the exceptional solution branches and the
degenerate BD coupling.
In particular, we recovered the standard
three-dimensional radiation cosmology
with a constant scalar field and identified
a distinct branch in which constant matter
density and a constant scalar potential
generated a time-dependent effective
cosmological term.
Tables~\ref{tab:BD-B2-GR} and~\ref{exc_branches}
highlighted the physical significance of
these exceptional configurations and
clarified why singularities in the generic
parametrization did not necessarily
correspond to singular cosmological solutions.

To clarify the gravitational role of the
BD scalar field, we first examined its
effective-fluid description while retaining
the field-dependent gravitational coupling
(Formulation~I).
We established analytical relations among
the density parameters, EoS parameters,
and deceleration parameter, and determined
the corresponding admissible intervals
of the BD coupling parameter.
In particular, we showed that accelerated
expansion in the presence of positive-density
ordinary matter with nonnegative pressure
required a decreasing BD scalar field.

To assess the physical admissibility of
the solutions beyond their expansion
properties, we systematically investigated
the four standard energy conditions for
ordinary matter, the effective scalar
sector, and their combined contribution.
The corresponding tables provided a
systematic classification of the parameter
space and distinguished mathematically
admissible solutions from those satisfying
additional physical requirements.
We also identified the dimensional
dependence of the strong energy condition,
thereby clarifying an essential difference
between three- and four-dimensional
cosmological interpretations.

The motivation for introducing Formulation~II
was to determine how a separately conserved
effective scalar sector could alter the
physical interpretation of the same
Jordan-frame cosmological background.
By recasting the gravitational equations
in an Einstein-like form, we obtained
a conserved effective scalar fluid without
modifying either the underlying geometry
or the ordinary-matter sector.

A central result of this comparison was
that a constant scalar EoS parameter in
Formulation~I could correspond to a
dynamically evolving EoS parameter in
Formulation~II.
We demonstrated that the conserved effective
scalar sector could cross the phantom divide
even in a decelerating universe, while the
total effective source continued to satisfy
the null energy condition.
We determined the crossing time analytically
and identified a characteristic timescale
ratio independent of the scalar and matter
normalizations.
Furthermore, we distinguished the effective
fluid singularity from the genuine initial
curvature singularity, showing that neither
the vanishing of the effective scalar density
nor the subsequent phantom-divide crossing
represented a geometrical singularity.

The analytical classifications and graphical
results provided complementary insights
into these phenomena.
Figure~\ref{bd_eos_evolution} illustrated
the contrasting evolution of the scalar
EoS parameters, while
Fig.~\ref{bd_parameter_space} identified
the admissible regions for representative
ordinary-matter sources, including the
restrictions associated with a positive
fundamental scalar kinetic coefficient.
Figure~\ref{scalar-evolution} clarified
the successive stages of the conserved
effective scalar evolution and their
relationship to the phantom transition.

We further established that, despite
the different energy conditions associated
with the individual scalar sectors,
the energy conditions for the total
effective source were equivalent in
both formulations.
This equivalence followed from the
tensorial structure of the two descriptions
and was therefore independent of the
particular cosmological solutions.
The combined analysis revealed that
effective phantom behavior was a property
of the adopted scalar-sector decomposition
rather than an unambiguous indication
of phantom background expansion.
These findings highlighted the importance
of distinguishing geometrical predictions
from the physical interpretation of
effective gravitational sources.

To determine whether the exact BD solutions
admitted a consistent general-relativistic
limit, we examined their large-coupling
behavior both with and without a scalar
potential.
We showed that the convergence of the BD
scalar field to a constant was not, by
itself, sufficient to guarantee the
recovery of GR.
Instead, the asymptotic suppression of
the scalar kinetic contribution imposed
an additional consistency requirement.

For the regular potential-free branch,
we established the recovery of GR under
the appropriate matter and expansion
conditions.
For the nonvanishing-potential family,
we identified the required asymptotic
behavior of the scalar field and showed
that the temporal scaling of the solutions
permitted only a vanishing effective
cosmological constant in the regular
GR limit.
These results clarified the distinction
between a constant-scalar limit and
a genuine general-relativistic limit
within the solution families considered.

Beyond the three-dimensional cosmological
framework, we examined two complementary
higher-dimensional interpretations of BD gravity.
Within the KK correspondence, we identified
the BD scalar field with the volume of the
compact internal space and determined the
coupling parameter solely from the number
of extra dimensions.
The resulting scalar potential was geometrically
determined by the internal curvature and the
higher-dimensional cosmological constant.
By comparing the curvature-induced potential
with the power-law potential considered in this
work, we established explicit relations
among the BD coupling parameter, the potential
exponent, and its amplitude.
This correspondence, however, was restricted
to the gravitational and scalar sectors,
since no independent ordinary-matter component
emerged within the adopted KK construction.

By contrast, within MBDT, compactification was
not required, the BD scalar field was inherited
from the higher-dimensional theory, and the
coupling parameter remained unchanged under
dimensional reduction.
Furthermore, both the ordinary-matter sector
and the scalar potential could
emerge geometrically from higher-dimensional
vacuum BD gravity.
These two frameworks thus provided distinct
geometrical perspectives on the origin of
lower-dimensional BD cosmologies.

Taken together, our findings went beyond
the construction of exact solutions in
a lower-dimensional spacetime.
They clarified the interplay between
dimensionality, scalar-field dynamics,
physical admissibility, and the interpretation
of effective gravitational sources.
In particular, the distinction between
dimension-dependent dynamical restrictions
and structural properties of the effective
descriptions provided a basis for extending
the present analysis to other spacetime
dimensions.

Motivated by these dimensional correspondences,
an interesting open problem is to investigate
whether the exact three-dimensional BD
cosmological solutions obtained in this work
can serve as the starting point for reconstructing
dynamically consistent four-dimensional BD
configurations with potentially distinct
coupling parameters.
Unlike conventional dimensional reduction,
this inverse approach would proceed from
lower-dimensional solutions toward their
possible higher-dimensional realizations.
The existence and geometrical properties of
such configurations remain to be investigated.

\section{Acknowledgments}
SMMR and PM acknowledge the FCT grant \textbf{UID/212/2025} Centro de Matem\'{a}tica 
e Aplica\c{c}\~{o}es da Universidade da Beira Interior plus
the COST Actions CA23130 (Bridging high and low energies in search of
quantum gravity (BridgeQG)) and CA23115 (Relativistic Quantum Information (RQI)).


\bibliographystyle{unsrt}
\bibliography{3DBDRef}

\end{document}